\documentclass[aps,pra,twocolumn, superscriptaddress]{revtex4-2}

\usepackage{graphicx}
\usepackage{amsmath}
\usepackage{amssymb}
\usepackage{braket}
\usepackage{hyperref}
\usepackage{xcolor}

\usepackage{newtxtext}
\usepackage{newtxmath}

\DeclareMathOperator{\Tr}{tr}
\DeclareMathOperator{\Span}{span}
\newcommand{\kerop}{\operatorname{ker}}
\newcommand{\id}{I}
\newcommand{\Qc}{\;,}
\newcommand{\Qd}{\;.}

\begin{document}

\title{Moment-constrained certification of bosonic superposition states}

\author{\v{S}imon Br\"{a}uer}
\affiliation{Center for Hybrid Quantum Networks (Hy-Q), Niels Bohr Institute, University of Copenhagen, Jagtvej 55A, DK-2200 Copenhagen, Denmark}

\author{Jan Provazn\'{i}k}
\affiliation{Department of Optics, Palack\'y University, 17. listopadu 1192/12, 77146 Olomouc, Czech Republic}

\author{Michal Matul\'{i}k}
\affiliation{Department of Optics, Palack\'y University, 17. listopadu 1192/12, 77146 Olomouc, Czech Republic}

\author{Petr Marek}
\affiliation{Department of Optics, Palack\'y University, 17. listopadu 1192/12, 77146 Olomouc, Czech Republic}

\author{Jarom\'{i}r Fiur\'{a}\v{s}ek}
\affiliation{Department of Optics, Palack\'y University, 17. listopadu 1192/12, 77146 Olomouc, Czech Republic}

\date{\today}

\begin{abstract}

We introduce a simple framework for certifying bosonic superposition states without full quantum-state tomography. A vanishing expectation value of a suitably designed positive semi-definite operator~$\hat{C}$ restricts the state to a low-dimensional subspace, the kernel of~$\hat{C}$, and the expectation value of one additional operator faithfully and reliably resolves the desired superposition within this subspace. We develop this construction for coherent cat states, superpositions of oppositely squeezed vacua, and superpositions of Fock states. Our constructions employ operators whose expectation values are experimentally easily accessible in a typical quantum-optical setting. For imperfect state preparation, we show how to obtain bounds on fidelity and symmetry observables through convex optimization. Our results reveal that highly non-classical states with infinite stellar rank can be reliably characterized using a small targeted set of experimentally accessible operator expectation values.
\end{abstract}

\maketitle

\section{Introduction}
\label{sec:introduction}

Bosonic systems provide unique possibilities for quantum information processing, sensing, and communication, but their use beyond Gaussian protocols requires reliable preparation and certification of non-Gaussian states~\cite{Weedbrook2012,Walschaers2021,LachmanFilip2022}. Schr\"odinger cat states are a central example. Their superpositions of macroscopically distinguishable field configurations support bosonic qubit encodings and autonomous error protection, and have been realized in propagating optical fields, superconducting resonators, trapped ions, and mechanical systems~\cite{Ourjoumtsev2006,NeergaardNielsen2006,Konno2021,Mirrahimi2014,Leghtas2015,Grimm2020,Ofek2016,Monroe1996,Bild2023}.

The most direct comparison between a prepared state~$\hat{\rho}$ and an ideal target~$\ket{\psi}$ is the fidelity ${F=\bra{\psi}\hat{\rho}\ket{\psi}}$. Its exact evaluation, however, usually requires reconstruction of the state in a sufficiently large Fock space. Full tomography may therefore demand many measurement settings and a detailed model of the detection process~\cite{Lvovsky2009Mar}. More economical certification strategies instead ask which properties can be determined from incomplete data~\cite{Gross2010,FlammiaLiu2011,Aolita2015,FiurasekJezek2013,Chabaud2021Jun}.

Going beyond fidelity, we can characterize the quantum state by mean values of a finite set of suitably chosen operators. This leads to the powerful concepts of stabilizers and nullifiers~\cite{Gu2009Jun,Marek2024May, Kala2025May,Brauer2026Jul}. An operator~$\hat{K}$ is a stabilizer of a state~$\ket{\psi}$ if ${\hat{K}\ket{\psi}=\ket{\psi}}$, while an operator~$\hat{G}$ is a nullifier if~${\hat{G}\ket{\psi}=0}$. A classic example is the two-qubit Bell state ${\frac{1}{\sqrt{2}}(\ket{00}+\ket{11})}$ which is stabilized by ${\hat{\sigma}_X\otimes\hat{\sigma}_X}$ and ${\hat{\sigma}_Z\otimes\hat{\sigma}_Z}$. Likewise, the two-mode EPR state is nullified by the linear combinations of position and momentum quadrature operators ${\hat{x}_A+\hat{x}_B}$ and ${\hat{p}_A-\hat{p}_B}$~\cite{Braunstein2005Jun}.

Applying these concepts to even and odd coherent cat states, we can choose the nullifier ${\hat{G}=\hat{a}^2-\alpha^2}$ to restrict the infinite dimensional Hilbert space to a two-dimensional subspace spanned by the coherent states $\ket{\pm\alpha}$~\cite{Brauer2026Catability}. The odd and even superposition states $\ket{\alpha}\pm\ket{-\alpha}$ can then be distinguished with the use of the photon-number parity operator~$\hat{\Pi}$. The Hermitian operators $\hat{G}^\dagger\hat{G}$ and~$\hat{\Pi}$ can be combined together to form the so-called catability operator, whose expectation value, normalized to the corresponding Gaussian reference value, defines catability and provides a quantitative witness of non-Gaussianity~\cite{Brauer2026Catability, Provaznik2026Stellar, Matulik2026KerrCats}. Catability operator can be interpreted as a parent operator whose unique ground state is the even (or odd) cat state.

In optical experiments, moments of creation and annihilation operators can be straightforwardly estimated from homodyne detection~\cite{Shchukin2005Oct}. However, the determination of the mean value of the parity operator~$\hat{\Pi}$ can be more challenging and may require state reconstruction, photon number resolving measurements, or sophisticated data processing methods, especially in the presence of losses, since it amounts to determination of the value of the Wigner function at the origin of phase space~\cite{Banaszek1999Jul}. It is therefore pertinent to ask whether the parity operator could be replaced by a different operator, whose mean value can be experimentally determined more easily in optical settings.

Here we answer this question in affirmative. We show that, for certification purposes, measurement of the photon-number parity can be avoided and replaced by determination of the mean photon number~${\langle\hat{n}\rangle}$. The key insight is that the odd cat state has maximum mean photon number in the two-dimensional subspace spanned by~$\ket{\pm\alpha}$, while the even cat state has minimum mean photon number in this subspace. The states~${\ket{\alpha} \pm \ket{-\alpha}}$ can thus be certified by combining the vanishing expectation value of the positive semi-definite operator ${\hat{G}^\dagger\hat{G}}$ with the appropriate extremal value of ${\langle \hat{n}\rangle}$. Knowledge of expectation values of these two operators can prove that the certified state is a pure superposition cat state. Remarkably, this implies that the highly non-classical cat states with infinite stellar rank can be specified and certified by mean values of second moments of quadrature operators, together with a single higher-order moment ${\langle \hat{a}^{\dagger2}\hat{a}^2\rangle}$~\cite{Chabaud2020Feb}. Our approach works well for amplitudes~${|\alpha|\lesssim 1}$, where the mean photon numbers of the odd and even cat states are well separated.

The proposed method is not limited to superpositions of coherent states. To demonstrate this, we introduce an analogous construction for symmetric and antisymmetric superpositions of oppositely squeezed vacuum states~${\hat{S}(\pm r)\ket{0}}$. The common nullifier for these states can be constructed as a polynomial of fourth order in creation and annihilation operators, and the symmetric and antisymmetric superpositions can again be distinguished by their mean photon numbers. Notably, in this case the mean-photon-number difference does not vanish even for strong squeezing, although the required relative measurement precision may increase.

As a complementary example, we also consider coherent superpositions of two arbitrary Fock states. In this case photon-number moments can constrain the populations of the Fock states but are insensitive to their relative phase. The state certification therefore requires additional coherence-sensitive information, which can be obtained from an appropriate moment of the annihilation operator. This example illustrates that the resolving observables need not be the same for different sets of target states.

The rest of the paper is organized as follows. In Section~\ref{sec:coherent}, we consider the characterization of odd and even superpositions of coherent states. In Section~\ref{sec:squeezed}, we extend the method to superpositions of oppositely squeezed vacuum states, and in Section~\ref{sec:fock}, we treat superpositions of Fock states. In Section~\ref{sec:certification}, we present moment-constrained certification procedure, which uses the knowledge of a set of operator expectation values to establish bounds on state fidelity and other observables. Explicit illustrations of these bounds are provided in Section~\ref{sec:numerics}, where we consider states affected by optical loss. A discussion and generalization of the results is presented in Section~\ref{sec:discussion}, followed by conclusions in Section~\ref{sec:conclusion}.

\section{Coherent cat states}
\label{sec:coherent}

The normalized even and odd coherent cat states read
\begin{equation}\label{eq:coherent-cats}
    \ket{\alpha_s} = \frac{\ket{\alpha}+s\ket{-\alpha}} {\sqrt{2(1+s e^{-2|\alpha|^2})}} \Qc
    \quad 
    s = \pm1 \Qd
\end{equation}
Their Fock expansions contain only even photon numbers for ${s=+1}$ and only odd photon numbers for ${s=-1}$. They are therefore eigenstates of the parity operator, 
\begin{equation}\label{eq:parity}
    \hat{\Pi}=(-1)^{\hat{n}} \Qc
    \quad \hat{\Pi}\ket{\alpha_s}=s\ket{\alpha_s} \Qd
\end{equation}
Both constituent coherent states satisfy ${\hat{a}^2\ket{\pm\alpha}=\alpha^2\ket{\pm\alpha}}$, which gives the common nullifier 
\begin{equation}\label{eq:Gnullifier}
    \hat{G}_{\mathrm{coh}}(\alpha) =\hat{a}^2-\alpha^2 \Qd
\end{equation}
It is convenient to consider a positive semi-definite operator constructed from the nullifier~\eqref{eq:Gnullifier},
\begin{equation}\label{eq:coherent-branch}
    \begin{aligned}
        \hat{C}_{\mathrm{coh}}(\alpha) &=
        \hat{G}_{\mathrm{coh}}(\alpha)^\dagger 
        \hat{G}_{\mathrm{coh}}(\alpha) \\
        & = 
        \hat{n} (\hat{n} - 1) - \alpha^2 \hat{a}^{\dagger2} - \alpha^{*2} \hat{a}^2 + |\alpha|^4 \Qd
    \end{aligned}
\end{equation}
Its expectation value is determined by~${\langle\hat{n}(\hat{n}-1)\rangle}$ and the second moments~${\langle\hat{a}^2\rangle}$ and~${\langle\hat{a}^{\dagger 2}\rangle}$. The kernel is exactly
\begin{equation}\label{eq:coherent-kernel}
    \ker \hat{C}_{\mathrm{coh}}(\alpha) = 
    \Span \{\ket{\alpha_+}, \ket{\alpha_-} \} \Qc
\end{equation}
as follows from the two parity-preserving recurrence sequences of $(\hat{a}^2-\alpha^2)\ket{\psi}=0$. The complete proof is included in Sec.~S2 of the Supplemental Material~\cite{SM}. The only states within the two-dimensional subspace~\eqref{eq:coherent-kernel}, which are the eigenstates of the parity operator, are the odd and even cat states~\eqref{eq:coherent-cats}. Therefore, the positive semi-definite operator underlying conventional catability~\cite{Brauer2026Catability,Brauer2026Jul},
\begin{equation}\label{eq:coherent-parent}
    \hat{O}_{\mathrm{coh},s} = 
    \hat{C}_{\mathrm{coh}} + \gamma(\hat{\id}-s\hat{\Pi}) 
    \Qc \quad 
    \gamma >0 \Qc
\end{equation}
has~\eqref{eq:coherent-cats} as its unique ground states. Observing ${\langle \hat{O}_{\mathrm{coh},s}\rangle=0}$ certifies that the characterized state is $\ket{\alpha_s}$. Vanishing mean value of~$\hat{C}_{\mathrm{coh}}$ restricts the infinitely dimensional Hilbert space to the two-dimensional subspace~\eqref{eq:coherent-kernel}, and the parity-operator-based term selects one particular pure superposition state within this space.

We now show that determining the mean value of the parity operator is not necessary, and the superposition states~$\ket{\alpha_{\pm}}$ can be certified instead by their mean photon numbers
\begin{equation}\label{eq:coherent-number}
    \bar{n}_{\alpha,+} = |\alpha|^2\tanh |\alpha|^2 \Qc
    \quad 
    \bar{n}_{\alpha,-} = |\alpha|^2\coth |\alpha|^2 \Qd
\end{equation}
Since~$\hat{n}$ preserves parity, ${\braket{\alpha_+ | \hat{n} | \alpha_-}=0}$. Consequently, every state confined to the subspace~\eqref{eq:coherent-kernel} satisfies
\begin{equation}\label{eq:coherent-number-interval}
    \langle\hat{n} \rangle =
    p_+ \bar{n}_{\alpha,+} + p_{-} \bar{n}_{\alpha,-} \Qc
\end{equation}
where ${p_{s}= \braket{\alpha_s|\hat{\rho}|\alpha_{s}}}$ and ${p_++p_{-}=1}$.
This implies that ${\langle \hat{C}_{\mathrm{coh}}\rangle=0}$ together with ${\langle \hat{n}\rangle=\bar{n}_{\alpha,+}}$ certifies that the state is $\ket{\alpha_{+}}$ with certainty, and similarly ${\langle \hat{C}_{\mathrm{coh}}\rangle=0}$ and ${\langle \hat{n}\rangle=\bar{n}_{\alpha,-}}$ certifies the state to be $\ket{\alpha_{-}}$.
In a nutshell, the extremal expectation value of~$\hat{n}$ within the two-dimensional subspace~\eqref{eq:coherent-kernel} certifies the state to be a pure cat state. More generally, knowledge of the expectation values ${\langle \hat{C}_{\mathrm{coh}}\rangle}$ and ${\langle \hat{n}\rangle}$ allows one to establish bounds on state fidelity and mean parity, as discussed in Section~\ref{sec:certification}.

\begin{figure}[t]
    \centering
    \includegraphics[width=8.6cm]{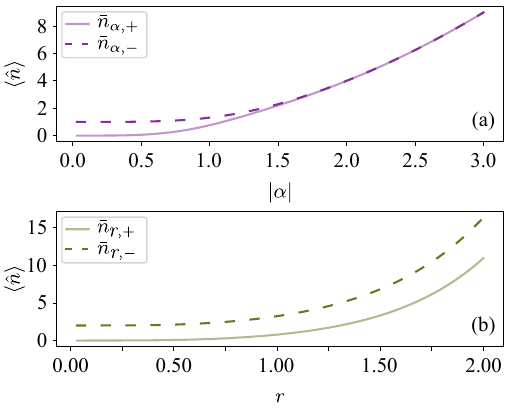}
    \caption{
        Mean-photon-number separation inside the two parent kernels. (a) For coherent cats, the even and odd means approach the common value $|\alpha|^2$ as the amplitude increases. (b) For superpositions of oppositely squeezed vacua, the symmetric and antisymmetric means remain separated over the displayed range. The curves are the exact analytical results for the ideal targets.
    }
    \label{fig:mean-separation}
\end{figure}

Practical applicability of this certification procedure requires sufficient gap between $\bar{n}_{\alpha,-}$ and $\bar{n}_{\alpha,+}$,
\begin{equation}\label{eq:coherent-separation}
    \bar{n}_{\alpha,-} - \bar{n}_{\alpha,+} = 
    \frac{2|\alpha|^2}{\sinh(2|\alpha|^2)} \Qd
\end{equation}
In the low-amplitude limit we have
\begin{equation}\label{eq:coherent-weak}
    \bar{n}_{\alpha,+} = |\alpha|^4+\mathcal O(|\alpha|^8) \Qc
    \quad \bar{n}_{\alpha,-} = 1+\frac{|\alpha|^4}{3} +\mathcal O(|\alpha|^8) \Qc
\end{equation}
consistent with ${\ket{\alpha_+}\rightarrow\ket{0}}$ and ${\ket{\alpha_-}\rightarrow\ket{1}}$. On the other hand, for large amplitudes the gap vanishes exponentially. The mean photon number is therefore most informative for ${|\alpha| \lesssim 1}$, see Fig.~\ref{fig:mean-separation}. Additional higher-order photon-number moments may improve the certification of imperfect states since they provide additional constraints. Nevertheless, the relative difference between the even and odd cat states remains exponentially suppressed at large amplitudes for any fixed moment order, as discussed in Sec.~S7 of the Supplemental Material~\cite{SM}. The requirement that ${\langle\hat{C}_{\mathrm{coh}}\rangle}$ vanishes or is sufficiently small remains necessary to exclude or suppress states outside the kernel subspace~\eqref{eq:coherent-kernel}.

\section{Superpositions of oppositely squeezed vacua}
\label{sec:squeezed}

The approach presented in the previous section is not limited to superpositions of coherent states. Here we consider superpositions of two pure squeezed vacuum states with vanishing coherent displacements and orthogonal orientations of squeezing ellipses~\cite{Azuma2026Jun}. For real $r$ we use
\begin{equation}\label{eq:squeezing}
    \ket{\pm r} = \hat{S}(\pm r)\ket{0} \Qc \quad 
    \hat{S}(r) = \exp\!\left[\frac{r}{2}(\hat{a}^{\dagger2} - \hat{a}^2)\right] \Qd
\end{equation}
The overlap of these two squeezed vacuum states is given by ${\kappa_r=\braket{r|-r}=[\cosh(2r)]^{-1/2}}$, and the normalized symmetric and antisymmetric superposition states read
\begin{equation}\label{eq:squeezed-targets}
    \ket{r_s} = \frac{\ket{r}+s\ket{-r}}{\sqrt{2(1+s\kappa_r)}} \Qc
    \quad s = \pm 1 \Qd
\end{equation}
The squeezed-vacuum expansion contains only even photon numbers, while changing ${r\rightarrow-r}$ alternates the sign between successive even Fock components. Consequently,
\begin{equation}\label{eq:squeezed-sectors}
    \ket{r_+} \in \Span \{\ket{4 \ell}     \}_{\ell \geq 0} \Qc
    \quad 
    \ket{r_-} \in \Span \{\ket{4 \ell + 2} \}_{\ell \geq 0} \Qd
\end{equation}
Ordinary parity cannot distinguish the states because both are even. The appropriate Hermitian operator that can select $\ket{r_s}$ reads
\begin{equation}\label{eq:Q4}
    \hat{Q}_4 = \cos\!\left(\frac{\pi}{2} \hat{n}\right) \Qc
    \quad 
    \hat{Q}_4\ket{r_s}=s\ket{r_s} \Qd
\end{equation}
It has eigenvalues $+1$ on ${n=0\bmod 4}$, $-1$ on ${n=2\bmod 4}$, and zero on odd photon numbers. Since the spectrum of $\hat{Q}_4$ lies in the interval~${[-1,1]}$, both ${\hat{\id}\mp\hat{Q}_4}$ are positive semi-definite.

The two squeezed states obey
\begin{equation}\label{eq:squeezed-linear}
    \hat{a}\ket{\pm r} = \pm\tanh r \hat{a}^\dagger\ket{\pm r} \Qd
\end{equation}
If we multiply~\eqref{eq:squeezed-linear} by~$\hat{a}^{\dagger}$ we obtain
\begin{equation}\label{eq:aux}
    \hat{n}\ket{\pm r} = \pm\tanh r \hat{a}^{\dagger 2}\ket{\pm r} \Qd
\end{equation}
To eliminate the opposite signs on the right-hand side of this expression, we multiply it by ${\hat{n}-2}$ and make use of the relation ${(\hat{n}-2)\hat{a}^{\dagger 2}=\hat{a}^{\dagger 2} \hat{n}}$. After some algebra we get
\begin{equation}\label{eq:squeezed-common-relation}
    (\tanh r)^2 \hat{a}^{\dagger 4} \ket{\pm r} 
    = \hat{n} (\hat{n}-2) \ket{\pm r} \Qd
\end{equation}
A common nullifier of $\ket{\pm r}$ is therefore
\begin{equation}\label{eq:squeezed-branch}
    \hat{G}_{\mathrm{sq}} (r) 
    = (\tanh r)^2 \hat{a}^{\dagger4}- \hat{n} (\hat{n} -2) \Qc
    \quad 
    \hat{C}_{\mathrm{sq}} 
    = \hat{G}_{\mathrm{sq}}^\dagger \hat{G}_{\mathrm{sq}} \Qd
\end{equation}
The condition~${\hat{G}_{\mathrm{sq}}(r)\ket{\psi}=0}$ yields a recurrence formula for Fock amplitudes~$c_n$ of~$\ket{\psi}$ that advances the photon number~$n$ by four. This recurrence has nontrivial solution only for even amplitudes~$c_{2n}$. There are two independent starting points~$c_0$ and~$c_2$ that generate the superposition states in~\eqref{eq:squeezed-sectors}. Hence
\begin{equation}\label{eq:squeezed-kernel}
    \ker \hat{C}_{\mathrm{sq}}(r) = \Span \{\ket{r_+},\ket{r_-} \} \Qd
\end{equation}
The proof is given in Sec.~S3 of the Supplemental Material~\cite{SM}. The symmetry-resolved parent operators
\begin{equation}\label{eq:squeezed-parent}
    \hat{O}_{\mathrm{sq},s} = \hat{C}_{\mathrm{sq}} + \gamma (\hat{\id} - s \hat{Q}_4)
    \Qc \quad \gamma>0 \Qc
\end{equation}
therefore have~$\ket{r_s}$ as unique zero-energy states. The structure is directly analogous to the coherent case, since~$\hat{C}_{\mathrm{sq}}$ selects the two-dimensional subspace spanned by~$\ket{\pm r}$, while~$\hat{Q}_4$ resolves the two superposition states~$\ket{r_{\pm}}$.

The nullifier~$\hat{G}_{\mathrm{sq}}$ is a fourth-order polynomial in creation and annihilation operators and the expectation value of~$\hat{C}_{\mathrm{sq}}$ contains moments up to eighth order. The complexity of the operator is thus higher than for the coherent cat states. A partial simplification is possible by observing that ${\hat{G}_{\mathrm{sq}}=\hat{a}^\dagger \hat{G}_{\mathrm{sq}}^\prime}$, where
\begin{equation}
    \hat{G}_{\mathrm{sq}}^\prime
    = (\tanh r)^2a^{\dagger 3}-\hat{a}^\dagger \hat{a}^2 +\hat{a} \Qd
\end{equation}
Since~$\hat{a}^\dagger$ is injective, $\hat{G}_{\mathrm{sq}}$ and~$\hat{G}_{\mathrm{sq}}^\prime$ nullify the same states. We can equivalently use~${\hat{G}_{\mathrm{sq}}^\prime}$ instead of $\hat{G}_{\mathrm{sq}}$. A normally ordered decomposition for $\hat{C}_{\mathrm{sq}}$ and ${\hat{C}_{\mathrm{sq}}^\prime=\hat{G}_{\mathrm{sq}}^{\prime \dagger} \hat{G}_{\mathrm{sq}}^\prime}$ is provided in Sec.~S3 of the Supplemental Material~\cite{SM}.

Importantly, within the subspace spanned by $\ket{\pm r}$, the superposition states~$\ket{r_+}$ and~$\ket{r_-}$ can be distinguished by their mean photon numbers ${\bar{n}_{r,s}=\braket{r_s|\hat{n}|r_s}}$ and the potentially challenging recovery of ${\langle \hat{Q}_{4} \rangle}$ is thus not required. Explicitly, we have
\begin{equation}\label{eq:squeezed-number}
    \bar{n}_{r,s} = \sinh^2 r \frac{1-s\kappa_r^3}{1+s\kappa_r} \Qd
\end{equation}
Thanks to~\eqref{eq:squeezed-sectors} we have ${\braket{r_+ |\hat{n}|r_-} = 0}$. Consequently, all the states~$\hat{\rho}$ confined to the kernel~\eqref{eq:squeezed-kernel} obey
\begin{equation}\label{eq:squeezed-number-interval}
    \langle\hat{n}\rangle = p_+ \bar{n}_{r,+} + p_{-}\bar{n}_{r,-} \Qc
\end{equation}
where now ${p_s=\braket{r_s|\hat{\rho}|r_s}}$. Within the subspace spanned by~$\ket{\pm r}$ the mean photon values $\bar{n}_{r,s}$ are extremal. Just like for the coherent state superpositions, vanishing~${\langle \hat{C}_{\mathrm{sq}}\rangle=0}$ together with~${\langle \hat{n}\rangle=\bar{n}_{r,s}}$ thus certify that the characterized state is the superposition state~$\ket{r_s}$.

Interestingly, the separation of the mean photon numbers,
\begin{equation}\label{eq:squeezed-separation}
    \bar{n}_{r,-} - \bar{n}_{r, +} = \frac{2\cosh^2r}{\sqrt{\cosh(2r)}} \Qc
\end{equation}
does not vanish even for strong squeezing, see Fig.~\ref{fig:mean-separation}. The required relative experimental precision may nevertheless increase in the strongly squeezed regime, since the mean photon numbers scale as~$e^{2r}$ while their difference only scales as~$e^{r}$.
For weak squeezing,
\begin{equation}\label{eq:squeezed-weak}
    \bar{n}_{r,+} = \frac{3}{2}r^4 + \mathcal{O} (r^6) \Qc
    \quad 
    \bar{n}_{r,-} = 2 + \frac{5}{2}r^4 + \mathcal{O} (r^6) \Qc
\end{equation}
consistent with ${\ket{r_+}\rightarrow\ket{0}}$ and~${\ket{r_-}\rightarrow\ket{2}}$ when~${r\rightarrow 0}$.

\section{Superpositions of Fock states}
\label{sec:fock}

As a third example, we consider symmetric and antisymmetric superpositions of two arbitrary Fock states~\cite{Fiurasek2005Sep},
\begin{equation}\label{eq:fock-target}
    \ket{\psi_s^{(n_1,n_2)}}=\frac{\ket{n_1}+s\ket{n_2}}{\sqrt{2}} \Qc
    \quad 
    s = \pm 1 \Qc
\end{equation}
with~${n_2>n_1}$ and photon-number difference~${d=n_2-n_1}$. The corresponding two-dimensional subspace spanned by the two states, $\ket{n_1}$ and~$\ket{n_2}$, is given by the Hermitian nullifier
\begin{equation}\label{eq:fock-branch-nullifier}
    \hat{G}_{\mathrm{F}}=(\hat{n} - n_1)(\hat{n} - n_2) \Qc
\end{equation}
and the corresponding positive semi-definite operator reads
\begin{equation}\label{eq:fock-branch}
    \hat{C}_{\mathrm{F}}^{(n_1,n_2)} 
    = \hat{G}_{\mathrm{F}}^{\dagger} \hat{G}_{\mathrm{F}}
    = \left[
        (\hat{n} - n_{1}) (\hat{n} - n_{2})
    \right]^2 \Qd
\end{equation}
Its kernel is exactly
\begin{equation}\label{eq:fock-kernel}
    \ker \hat{C}_{\mathrm{F}}^{(n_1,n_2)} = \Span \{
        \ket{\psi_+^{(n_1,n_2)}},
        \ket{\psi_-^{(n_1,n_2)}} 
    \} \Qd
\end{equation}
Thus, ${\hat{C}_{\mathrm{F}}^{(n_1,n_2)}}$ fixes the two Fock states participating in the superposition but leaves a twofold degeneracy corresponding to their symmetric and antisymmetric combinations. This is directly analogous to the coherent and squeezed constructions, where a suitable operator first restricts the Hilbert space to a two-dimensional target subspace.

Since the two states $\ket{\psi_{\pm}^{(n_1,n_2)}}$ have identical Fock-state populations, the second constraint must be sensitive to the coherence between~$\ket{n_1}$ and~$\ket{n_2}$. Such a constraint can be constructed directly from creation and annihilation operators. We define
\begin{equation}\label{eq:fock-coherence-nullifier}
    \hat{G}_{\mathrm{F},s} = 
    \sqrt{\frac{n_1!}{n_2!}} \, \hat{a}^d(\hat{n} - n_1) + s(\hat{n} - n_2)
    \Qd
\end{equation}
Taking into account that
\begin{equation}\label{eq:fock-ladder-action}
    \hat{a}^d\ket{n_2} = 
    \sqrt{\frac{n_2!}{n_1!}} \ket{n_1} \Qd
\end{equation}
it is easy to show that the superposition state~$\ket{\psi_{s}^{(n_1,n_2)}}$ is nullified by~${\hat{G}_{\mathrm{F},s}}$.
\begin{equation}\label{eq:fock-coherence-nullifier-zero}
    \hat{G}_{\mathrm{F},s} \ket{\psi_s^{(n_1,n_2)}} = 0 \Qc
\end{equation}
By contrast, the orthogonal superposition satisfies
\begin{equation}\label{eq:fock-opposite-action}
    \hat{G}_{\mathrm{F},s} \ket{\psi_{-s}^{(n_1,n_2)}} =
    -\sqrt{2} \, s d \, \ket{n_1}
    \neq 0 \Qd
\end{equation}
Hence~$\hat{G}_{\mathrm{F},s}$ removes the remaining degeneracy inside the subspace~\eqref{eq:fock-kernel} and singles out the desired relative sign. We associate with it the positive coherence-resolving operator
\begin{equation}\label{eq:fock-coherence-operator}
    \hat{D}_{\mathrm{F},s} = 
    \hat{G}_{\mathrm{F},s}^{\dagger} \hat{G}_{\mathrm{F},s}
    \geq 0 \Qd
\end{equation}
The common kernel of $\hat{C}_{\mathrm{F}}^{(n_1,n_2)}$ and $\hat{D}_{\mathrm{F},s}$ is therefore one-dimensional,
\begin{equation}\label{eq:fock-common-kernel}
    \ker \hat{C}_{\mathrm{F}}^{(n_1,n_2)} \cap 
    \ker \hat{D}_{\mathrm{F},s} = 
    \Span\{ \ket{\psi_s^{(n_1,n_2)}} \} \Qd
\end{equation}
A positive parent operator with the desired Fock superposition as its unique zero-energy state can consequently be written as
\begin{equation}\label{eq:fock-parent}
    \hat{O}_{\mathrm{F},s} = 
    \hat{C}_{\mathrm{F}}^{(n_1,n_2)} + \gamma\hat{D}_{\mathrm{F},s}
    \Qc\quad 
    \gamma > 0 \Qd
\end{equation}
Both contributions are positive semi-definite, so~${\hat{O}_{\mathrm{F},s} \ket{\psi_s^{(n_1,n_2)}}=0}$, while any state outside the subspace~\eqref{eq:fock-kernel} is penalized by~$\hat{C}_{\mathrm{F}}$ and the orthogonal superposition within the subspace is penalized by~$\hat{D}_{\mathrm{F},s}$ instead. Thus, $\hat{C}_{\mathrm{F}}$ selects the two-dimensional Fock-state subspace, whereas~$\hat{D}_{\mathrm{F},s}$ resolves the coherent superposition within it.

The overall normalization of~$\hat{G}_{\mathrm{F},s}$ is arbitrary: multiplying it by a positive constant leaves its kernel unchanged and merely rescales~$\hat{D}_{\mathrm{F},s}$, which can be absorbed into the weight~$\gamma$. The construction therefore applies to arbitrary pairs~${(n_1, n_2)}$ and provides a direct operator-level analogue of the structure used for coherent and squeezed superpositions.

Alternatively, instead of the full nullifier~\eqref{eq:fock-coherence-nullifier}, we can utilize the expectation value of~$\hat{a}^d$. Although this latter operator is not a nullifier of the superposition states, its expectation value contains information about the coherence between the two Fock states. In particular, for any superposition state~${c_1 \ket{n_1} +c_2 \ket{n_2}}$ with~${|c_1|^2+|c_2|^2=1}$ we have
\begin{equation}
    \langle\hat{a}^d\rangle = \sqrt{\frac{n_2!}{n_1!}} c_1^\ast c_2 \Qd
\end{equation}
The absolute value of~${\langle\hat{a}^d\rangle}$ is maximized when the state is pure and is a balanced superposition of~$\ket{n_1}$ and~$\ket{n_2}$, where~${|c_1|=|c_2|=\frac{1}{\sqrt{2}}}$. The relative phase in the superposition is then determined by the phase of ${\langle\hat{a}^d\rangle}$. For the symmetric and antisymmetric superposition states~\eqref{eq:fock-target} considered here, it is sufficient to impose
\begin{equation}
    \langle\hat{C}_{\mathrm{F}}^{(n_1,n_2)}\rangle=0 \Qc \quad
    \langle \hat{a}^d \rangle = \frac{s}{2}\sqrt{\frac{n_2!}{n_1!}} \Qd
\end{equation}
These two conditions certify that the characterized state is pure and equal to~$\ket{\psi_s^{(n_1,n_2)}}$. For odd~$d$ we can use the moment of quadrature operator~$\hat{x}^d$ instead of~$\hat{a}^d$, where ${\hat{x}=(\hat{a}+\hat{a}^\dagger)/\sqrt{2}}$. For odd~$d$, ${\braket{n_j|\hat{x}^d|n_j}=0}$ due to odd parity. Consequently, 
\begin{equation*}
    \braket{ \psi_-^{(n_1,n_2)} | \hat{x}^d |\psi_+^{(n_1,n_2)} }
    = \frac{1}{2} 
        (\bra{n_1} - \bra{n_2}) \hat{x}^d
        (\ket{n_1} + \ket{n_2})
    = 0
\end{equation*}
for odd $d$, and the state $\ket{\psi_s^{(n_1,n_2)}}$ is certified within the two-dimensional subspace~\eqref{eq:fock-kernel} when
\begin{equation}
    \langle\hat{x}^d\rangle
    = \frac{s}{2^{d/2}} \sqrt{\frac{n_2!}{n_1!}} \Qd
\end{equation}

\section{Moment-constrained certification}
\label{sec:certification}

In practice, the generated states will differ from the ideal target pure states due to various imperfections, decoherence and noise. Moreover, the measurements of the operator expectation values will be affected by statistical fluctuations. Consequently, a finite set of expectation values will generally not determine the state~$\hat{\rho}$ uniquely. Nevertheless, the available information can be used to establish bounds on the fidelity and other properties of the characterized state.

We first illustrate this procedure on the characterization of coherent cat states based on the knowledge of the expectation values of~$\hat{C}_{\mathrm{coh}}$ and~$\hat{n}$. Consider a bounded Hermitian operator~$\hat{S}$. Its mean value~${\langle \hat{S} \rangle = \Tr(\hat{\rho}\hat{S})}$ can be lower bounded by solving the following convex optimization problem
\begin{equation}\label{eq:sdp}
    \begin{aligned}
        \underset{\hat{\rho}}{\text{minimize }} \quad 
        & S^\ast = \Tr (\hat{S}\hat{\rho}) \\
        \text{subject to} \quad
        & \hat{\rho} \geq 0 \Qc \\
        & \Tr (\hat{\rho}) = 1 \Qc \\
        & \Tr(\hat{n}\hat{\rho}) = \bar{n} \Qc \\
        & \Tr (\hat{C}_{\mathrm{coh}}\hat{\rho}) = \bar{C}_{\mathrm{coh}} \Qc \\
    \end{aligned}
\end{equation}
where~$\bar{C}_{\mathrm{coh}}$ and~$\bar{n}$ denote the measured expectation values of~$\hat{C}_{\mathrm{coh}}$ and~$\hat{n}$. 
Choosing~${\hat{S}= \ket{\alpha_s}\!\bra{\alpha_s}}$ we obtain a lower bound on the state fidelity~${F = \braket{\alpha_s | \hat{\rho} | \alpha_s}}$, whereas setting ${\hat{S}=\hat{\Pi}}$ yields a lower bound on state parity. To obtain upper bounds, we can simply replace~$\hat{S}$ by~$-\hat{S}$ in~\eqref{eq:sdp}.

Thus, fidelity and state parity can be certified without full tomography. The operators~$\hat{C}_{\mathrm{coh}}$ and~$\hat{n}$ play complementary roles: sufficiently small~$\bar{C}_{\mathrm{coh}}$ restricts leakage outside the target two-dimensional subspace spanned by~$\ket{\pm\alpha}$, while the knowledge of~$\bar{n}$ helps to distinguish the states~$\ket{\alpha_{\pm}}$ within this subspace.

The lower and upper bounds on the expectation value of the parity operator, $\bar{\Pi}_{\min}$ and~$\bar{\Pi}_{\max}$, immediately bound the experimentally relevant catability numerator
\begin{equation}\label{eq:catability-numerator}
    \bar{O}_s = \langle \hat{C}_{\mathrm{coh}}\rangle + \gamma(1-s\langle \hat{\Pi}\rangle) \Qc
\end{equation}
where $\gamma>0$. For example, for the even parity target ($s=+1$), 
\begin{equation}\label{eq:Oplus-interval}
    \bar{C}_{\mathrm{coh}}+\gamma(1-\bar{\Pi}_{\max}) 
    \leq \bar{O}_{+} 
    \leq \bar{C}_{\mathrm{coh}} + \gamma (1-\bar{\Pi}_{\min}) \Qd
\end{equation}
Division by the separately calculated Gaussian threshold~$B_s$ converts this interval directly into a catability interval. In particular, if the upper bound on $\bar{O}_s$ is smaller than~$B_s$ then every state compatible with the measurements violates the Gaussian threshold.

The optimization problem introduced in~\eqref{eq:sdp} is a semi-definite program~(SDP)~\cite{VandenbergheBoyd1996}. It is convenient to formulate the corresponding dual problem
\begin{equation}\label{eq:sdp-dual}
    \begin{aligned}
        \underset{y_j}{\text{maximize }} \quad 
        & s^\ast = y_0+y_1 \bar{C}_{\mathrm{coh}}+y_2\bar{n} \\
        \text{subject to} \quad
        & \hat{S} \geq y_0 \hat{\id} + y_1 \hat{C}_{\mathrm{coh}} + y_2 \hat{n} \Qd
    \end{aligned}
\end{equation}
The dual problem involves optimization over three real parameters~$y_j$ only. Any dual-feasible coefficients~$y_j$ yield a lower bound for the primal problem~\eqref{eq:sdp}, with~$\langle \hat{S}\rangle \geq s^\ast$. 

In practice, the SDP~\eqref{eq:sdp-dual} can be solved by truncating the Fock space at some cutoff~$\ket{N}$ and choosing large enough~$N$. Obtaining a rigorous lower bound on~${\langle \hat{S}\rangle}$ nevertheless requires proving that the operator 
\begin{equation}\label{Hinequality}
    \hat{H} = \hat{S}-y_0\hat{\id}-y_1\hat{C}_{\mathrm{coh}} - y_2\hat{n} \Qc
\end{equation}
which acts on the full infinite-dimensional Fock space, is positive semi-definite. In Sec.~S5 of the Supplemental Material~\cite{SM} we provide an explicit procedure to verify that~${\hat{H} \geq 0}$. If this check is not passed, we can slightly decrease the value of~$y_0$ to ensure the positive semi-definiteness of~$\hat{H}$. For the examples considered in the next section, these corrections of~$y_0$ become extremely small, with negligible reduction of the numerically obtained lower bound~$s^\ast$. 

With appropriate choice of operators and constraints, the optimization procedure presented above can be applied also to the superpositions of squeezed vacua and superpositions of Fock states. More generally, if the expectation values ${\bar{M}_k=\Tr(\hat{\rho}\hat{M}_k)}$ of~$K$ different operators~$\hat{M}_k$ are known, then a lower bound on the expectation value of some Hermitian operator~$\hat{S}$ can be derived by minimizing ${\Tr(\hat{\rho}\hat{S})}$ under the constraints ${\Tr(\hat{\rho}\hat{M}_k)=\bar{M}_k}$, ${\Tr(\hat{\rho})=1}$, and~${\hat{\rho} \geq 0}$. The corresponding dual semi-definite program reads
\begin{equation}\label{eq:sdp-dual_general}
    \begin{aligned}
        \underset{y_0,~y_k}{\text{maximize }} \quad 
        & s^\ast=y_0+\sum_{k=1}^K y_k \bar{M}_{k} \\
        \text{subject to} \quad
        & \hat{S} \geq y_0\hat{\id}+\sum_{k=1}^K y_k\hat{M}_k \Qd
    \end{aligned}   
\end{equation}

Experimental uncertainties can be incorporated without changing the convex structure: the equality constraints in~\eqref{eq:sdp} can be replaced by confidence intervals for the measured expectation values, 
\begin{equation*}
    M_{k,-} 
    \leq \Tr(\hat{M}_{k}\hat{\rho}) 
    \leq M_{k,+} \Qd
\end{equation*}
The interval can be for instance chosen to cover the~$3\sigma$ interval of statistical uncertainty. The dual problem~\eqref{eq:sdp-dual_general} then changes as follows,
\begin{equation}
    \begin{aligned}
        \underset{\substack{y_0 \in \mathbb{R} \\ y_{k}, z_{k} \ge 0}}{\text{maximize}} \quad 
        & s^\ast=y_0 +\sum_{k=1}^K \left(y_{k} M_{k,-} - z_{k} M_{k,+}\right) \\
        \text{subject to} \quad
        & \hat{S} - y_0 \hat{\id} -\sum_{k=1}^K (y_k - z_k)\hat{M}_{k} \geq 0 \Qd
    \end{aligned}
\end{equation}
Convex optimization can be also used to lower bound the population inside the kernel of the relevant positive semi-definite operator~$\hat{C}$ such as~$\hat{C}_{\mathrm{coh}}$ or~$\hat{C}_{\mathrm{sq}}$. We simply set~${\hat{S}=\hat{P}_C}$, where~$\hat{P}_C$ stands for the projector onto~${\ker \hat{C}}$. 

A simple lower bound on~${\Tr(\hat{\rho}\hat{P}_C)}$ can be also obtained directly from the expectation value~${\bar{C}=\Tr(\hat{\rho}\hat{C})}$. Let~${\Delta_C>0}$ be the smallest nonzero spectral value of~$\hat{C}$. Then
\begin{equation}
    \hat{C} \geq \Delta_C(\hat{\id} -\hat{P}_C) \Qc
\end{equation}
which implies
\begin{equation}\label{eq:kernel-population-bound}
    \Tr(\hat{\rho}\hat{P}_C)
    \geq 1-\frac{\bar{C}}{\Delta_C} \Qd
\end{equation}
The ratio~$\bar{C}/\Delta_C$ therefore bounds the population outside the target subspace. 

\section{Numerical certification under photon loss}
\label{sec:numerics}
        
We illustrate the certification for the even coherent cat~$\ket{\alpha_+}$ with~${|\alpha|=0.8}$ and the symmetric squeezed superposition~$\ket{r_+}$ with ${r=0.65}$. Imperfections are introduced by a single-mode pure-loss channel~\cite{Weedbrook2012}. For an initial state~$\hat{\rho}_0$,
\begin{equation}\label{eq:loss-channel}
    \hat{\rho}_\eta 
    = \mathcal{L}_\eta(\hat{\rho}_0) 
    = \sum_{\ell=0}^{\infty} \hat{E}_\ell(\eta)\hat{\rho}_0\hat{E}_\ell^\dagger(\eta) \Qc
\end{equation}
with Kraus operators~\cite{ivan2011}
\begin{equation}\label{eq:loss-kraus}
    \hat{E}_\ell(\eta) 
    = \sum_{n=\ell}^{\infty} 
        \sqrt{\binom{n}{\ell}} 
        \eta^{(n-\ell)/2}(1-\eta)^{\ell/2} 
        \ket{n-\ell}\!\bra{n} \Qd
\end{equation}
The intensity transmissivity~$\eta=1$ describes the ideal state, while decreasing~$\eta$ corresponds to increasing photon loss. For both examples, we use two measured observables in the general SDP formulation of Section~\ref{sec:certification}. The corresponding positive operator~$\hat{C}_{\mathrm{target}}$ which is chosen to be either~$\hat{C}_{\mathrm{coh}}$ or~$\hat{C}_{\mathrm{sq}}$, and the photon-number operator~$\hat{n}$. For each~$\eta$, we calculate the two inputs of the optimization,
\begin{equation}\label{eq:numerical-inputs}
    \bar{C}_\eta = \Tr(\hat{\rho}_\eta\hat{C}_{\mathrm{target}}) \Qc
    \quad \bar{n}_\eta=\Tr(\hat{\rho}_\eta\hat{n}) \Qd
\end{equation}
The optimization is evaluated in truncated Fock spaces of dimensions~${N_{\mathrm{coh}}=24}$ and~${N_{\mathrm{sq}}=50}$, respectively~\cite{Provaznik2022Oct}. 

\begin{figure}[t]
    \centering
    \includegraphics[width=8.6cm]{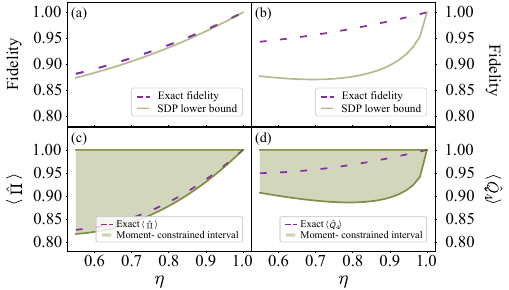}
    \caption{
        Moment-constrained certification under pure photon loss. The left column corresponds to the even coherent cat~$\ket{\alpha_+}$ with~$|\alpha|=0.8$, and the right column to the symmetric squeezed superposition~$\ket{r_+}$ with~${r=0.65}$. (a,~b) Exact target fidelity and the finite-dimensional SDP lower bound obtained from the measured constraints~$\bar{C}_\eta$ and~$\bar{n}_\eta$. (c,~d) Exact symmetry expectations and the finite-dimensional SDP intervals compatible with the same two measured quantities. Exact fidelities and symmetries are shown only as numerical benchmarks and are not supplied to the semi-definite programs.
    }
    \label{fig:loss-certification}
\end{figure}

To establish rigorous fidelity lower bounds, we have to explicitly verify the dual operator inequality~\eqref{Hinequality} on the full Fock space. The verification combines analytical bounds on the infinite Fock-space tail with numerical checks of positive semi-definiteness of finite matrices. Details are provided in Sec.~S5 of the Supplementary Material~\cite{SM}. We find that the rigorous lower bounds are lower only by~${\approx 10^{-6}}$ than the bounds obtained by solving the truncated SDP. This confirms that the Fock state cut-offs are chosen sufficiently large and the truncated SDP yields reliable results.  

Figure~\ref{fig:loss-certification} shows that the two measured quantities provide nontrivial information about both fidelity and Fock-space structure of the state. For the coherent cat, the numerical fidelity lower bound closely follows the exact value throughout the displayed loss range. For the squeezed target, the bound is less tight but remains nontrivial, indicating that the constraints admit a larger family of compatible states. The difference quantifies the information not fixed by the provided operator expectation values. If available, additional expectation values could be included as further linear constraints to obtain a tighter certificate. The lower panels display the true expectation values of the parity operator~${\langle \hat{\Pi} \rangle}$ and the operator~$\hat{Q}_4$, respectively, together with the lower and upper bounds obtained by solving the SDPs. For the examples considered, the upper bounds remain close to the algebraic maximum $+1$, while the lower bounds change with loss and need not vary monotonically.

\section{Discussion and generalization}
\label{sec:discussion}

The examples discussed in previous sections illustrate a common certification strategy. A positive semi-definite operator~$\hat{C}$ is constructed such that its kernel forms a two-dimensional subspace spanned by the target superposition states~$\ket{\psi_{+}}$ and~$\ket{\psi_{-}}$. If~${\langle \hat{C} \rangle=0}$, then the characterized state must lie in this subspace. An expectation value of another operator $\hat{M}$ then selects a unique pure state within this subspace. The operator~$\hat{M}$ could be another nullifier whose common kernel, together with~$\hat{C}$, contains only one state~$\ket{\psi_{s}}$.

In the present work, we have instead focused on operators~$\hat{M}$ that do not have to be nullifiers. Let us assume that the two superposition states are orthogonal, ${\braket{\psi_{-}|\psi_{+}}=0}$. For Hermitian~$\hat{M}$, a necessary and sufficient condition to faithfully identify and certify~$\ket{\psi_{+}}$ and~$\ket{\psi_{-}}$ is that~$\ket{\psi_{\pm}}$ are eigenstates of~${\hat{P}_C \hat{M} \hat{P}_C}$ with distinct eigenvalues, where~$\hat{P}_C$ is a projector onto~${\ker \hat{C}}$. Explicitly, this is equivalent to
\begin{equation}\label{Mconditions}
    \braket{\psi_1|\hat{M} |\psi_{2}} = 0 \Qc \quad 
    \braket{\psi_1|\hat{M} |\psi_{1}} \neq \braket{\psi_2|\hat{M} |\psi_{2}} \Qd
\end{equation}
For non-Hermitian~$\hat{M}$ the necessary and sufficient condition is that some Hermitian operator 
\begin{equation*}
    \hat{M}_\theta = \hat{M}e^{i\theta}+\hat{M}^\dagger e^{-i\theta}
\end{equation*}
satisfies the conditions~\eqref{Mconditions}.
    
\begin{figure*}[t!]
    \centering
    \includegraphics[width=\textwidth]{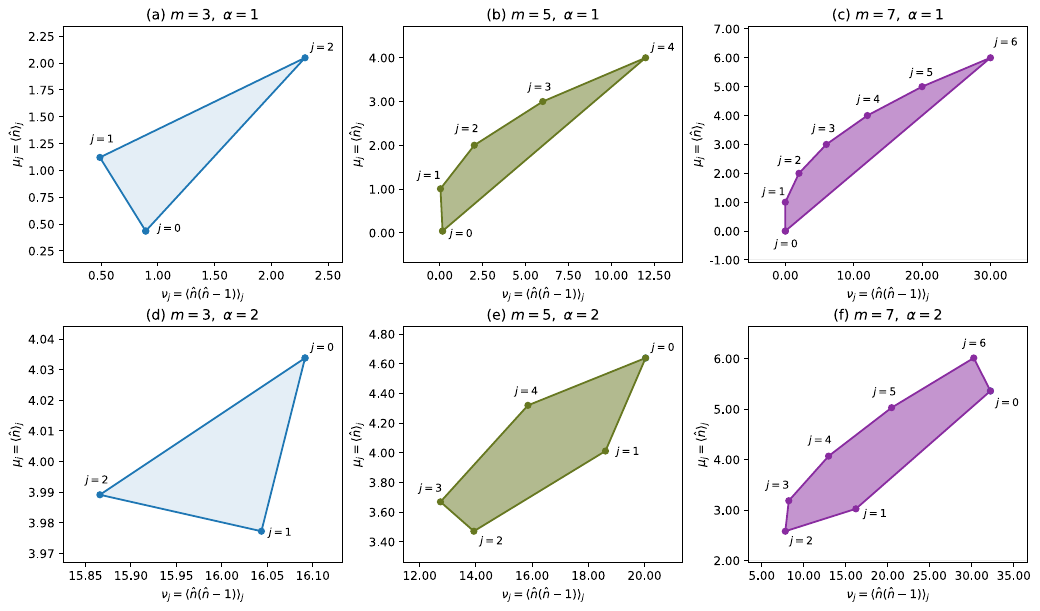}
    \caption{
        Convex geometry of the first two factorial photon-number moments for multicomponent coherent cat states. The moment vectors ${\vec{q}_j=(\nu_j,\mu_j)}$, where~${\mu_j=\langle\hat{n}\rangle_j}$ and ${\nu_j=\langle\hat{n}(\hat{n}-1)\rangle_j}$, are shown for ${m=3,5,7}$ (columns) and ${\alpha=1,2}$ (rows). Each labeled vertex corresponds to an orthogonal superposition state $\ket{\alpha_j^{(m)}}$, while the shaded region represents the moment vectors of states supported on the common kernel of $\hat{C}_m$. Each vertex can be uniquely selected by an appropriate linear combination of the two moments. The axes are scaled independently in each panel.
    }
    \label{fig:moment-polygons}
\end{figure*}
    
In all the discussed examples, the operators~$\hat{C}$ are polynomials in~$\hat{a}$ and~$\hat{a}^\dagger$ operators. Therefore, they can be written as a linear combination of a finite number of normally-ordered moments~${\langle \hat{a}^{\dagger n}\hat{a}^m\rangle}$. The operators~$\hat{M}$ have the same structure, and they were chosen to be particularly simple; either the photon number operator~$\hat{n}$ or a power of the annihilation operator~$\hat{a}^d$. When characterizing quantum states of optical fields, the normally-ordered moments of~$\hat{a}$ and~$\hat{a}^\dagger$ can be estimated from quadrature statistics measured by homodyne detection. Let~${p(x_\theta|\theta)}$ denote the probability distribution of rotated quadrature~${\hat{x}_\theta=(ae^{-i\theta}+a^\dagger e^{i\theta})/\sqrt{2}}$. We have \cite{Richter1996Feb}
\begin{equation*}
    \begin{aligned}
        \langle \hat{a}^{\dagger n} \hat{a}^m\rangle & = \frac{m! n!}{\pi 2^{(m+n)/2} (m+n)!}  \\
        & \times \int_{0}^\pi \int_{-\infty}^\infty H_{m+n}(x_\theta)e^{i(m-n)\theta} p(x_\theta|\theta) \, \mathrm{d} x_\theta \, \mathrm{d} \theta \Qd
    \end{aligned}
\end{equation*}
When determining the normally-ordered moments up to the total order~${K=\max(m+n)}$, it suffices to sample~${K+1}$ quadratures with angles~${\theta_j=j\pi /(K+1)}$, ${0\leq j\leq K}$, and the integration over~$\theta$ can be replaced by a discrete Fourier transform. Moments of the photon number operator~${\langle \hat{n}^k\rangle}$, or equivalently the normally ordered moments~${\langle \hat{a}^{\dagger k}\hat{a}^k\rangle}$ can also be determined from photon counting measurements or even from the click statistics of multiplexed on-off detectors~\cite{Krishnaswamy2024Aug,Fiurasek2026Oct}.

The state characterization method can be extended to operators~$\hat{C}$ with higher-dimensional kernels~${\ker \hat{C}}$. A mean value of an operator~$\hat{M}$ uniquely certifies pure state~${\ket{\psi} \in \ker \hat{C}}$ against all states supported on ${\ker \hat{C}}$, including mixtures, exactly when~$\ket{\psi}$ is a non-degenerate extremal eigenstate of~${\hat{P}_C \hat{M} \hat{P}_C}$ on~${\ker \hat{C}}$. When the certified state~$\ket{\psi}$ is a superposition of~$m$ pure Gaussian states that span~${\ker \hat{C}}$, both operators~$\hat{C}$ and~$\hat{M}$ can be constructed as finite-degree polynomials in creation and annihilation operators.

If the goal is to certify every basis state from some orthonormal basis~${\{ \ket{\psi_j} \}_{j=1}^m}$, then expectation values of two suitably chosen operators~$\hat{M}_1$ and~$\hat{M}_2$ suffice. If the operators~$\hat{M}_{1}$ and~$\hat{M}_{2}$ are diagonal in the considered basis, that is, ${\braket{\psi_j|\hat{M}_{k}|\psi_{l}} = v_{kj} \delta_{jl}}$, then the states~$\ket{\psi_j}$ can be perfectly identified and distinguished within~${\ker \hat{C}}$ when every vector~${\vec{v}_{j}=(v_{1j},v_{2j})}$ represents a distinct vertex of a convex polygon which is the convex hull of the vectors~$\vec{v}_j$.

As an example, consider~$m$ coherent states~$\ket{\alpha e^{2\pi i k/m}}$ uniformly distributed on a circle in the phase space. The nullifier ${\hat{G}_m = \hat{a}^m-\alpha^m}$ defines the corresponding positive semi-definite operator ${\hat{C}_{m} = \hat{G}_{m}^{\dagger} \hat{G}_{m}}$ and the respective $m$-dimensional subspace ${\ker \hat{C}_{m}}$. Within this subspace, we can construct~$m$ mutually orthogonal superposition states
\begin{equation}\label{eq:general-m-headed}
    \ket{\alpha_j^{(m)}} \propto
        \sum_{k=0}^{m-1} e^{-i 2\pi k j/m} \ket{ \alpha e^{i 2\pi k/m} } \Qc
\end{equation}
where each state ${\ket{\alpha_j^{(m)}}}$ belongs to a separate photon-number residue class and is a superposition of Fock states~$\ket{m\ell+j}$, with~${\ell\in\mathbb N_0}$ and~${j=0,\ldots,m-1}$.

For~${|\alpha|>0}$, any superposition state~$\ket{\alpha_j^{(m)}}$ can be certified within the subspace ${\ker \hat{C}_{m}}$ by the first two normally ordered moments of photon number operator, 
\begin{equation*}
    \hat{M}_1 = \hat{a}^\dagger \hat{a} \quad \text{and} \quad
    \hat{M}_2 = \hat{a}^{\dagger 2} \hat{a}^2=\hat{n}(\hat{n}-1) \Qd
\end{equation*}
The operator~$\hat{M}$ that individually certifies each superposition state~$\ket{\alpha_j^{(m)}}$, can be constructed as~${\hat{M}=v\hat{n}+u\hat{n}(\hat{n}-1)}$, where the coefficients~$u$ and~$v$ depend on $m$, $j$, and~$\alpha$. Every basis superposition state~$\ket{\alpha_j^{(m)}}$ can be certified when the expectation values of~$\hat{n}$ and~${\hat{n}(\hat{n}-1)}$ are known simultaneously, as illustrated in Fig.~\ref{fig:moment-polygons}. This is a remarkably universal result, since the two operators do not depend on~$m$ and~$\alpha$. Moreover, knowledge of the higher factorial moments~${\langle(\hat{a}^\dagger)^\ell\hat{a}^\ell\rangle}$ up to~$m-1$ allows one to uniquely determine the populations of the~$m$ orthogonal states~$\ket{\alpha_j^{(m)}}$ within ${\ker \hat{C}_{m}}$. The complete construction and the proofs are given in Sec.~S6 of the Supplemental Material~\cite{SM}.

\section{Conclusions}
\label{sec:conclusion}

We have developed a moment-constrained framework for the certification of bosonic superposition states from a finite set of operator expectation values. The central ingredient is a positive semi-definite operator whose kernel defines a low-dimensional target subspace, supplemented by observables that resolve the desired state within this subspace. These observables can either provide additional nullifier constraints or distinguish the target states through their expectation values. For coherent cat states and superpositions of oppositely squeezed vacua, the mean photon number provides a particularly simple resolving observable, allowing the corresponding parity or modulo-four symmetry to be bounded without its direct measurement. For superpositions of Fock states, the same principle applies, but the relative phase has to be resolved by coherence-sensitive moments of the annihilation operator.

For imperfect states, the measured expectation values define a convex set of compatible density operators, and semi-definite optimization provides bounds on the target fidelity and unmeasured observables without requiring full quantum-state tomography. The pure-loss examples demonstrate numerically that a small targeted set of moments can retain substantial certification power even away from the ideal parent kernel. For two representative cases, we additionally establish fidelity certificates valid in the full infinite-dimensional Fock space, with bounds close to the finite-dimensional numerical results. The construction also extends to multicomponent coherent cat states, where the first two factorial photon-number moments, together with the common-nullifier constraint, are sufficient to certify any individual superposition state, independently of the number of components. The corresponding moment vectors form the vertices of a convex polygon, allowing each target state to be uniquely distinguished by an appropriate linear combination of these moments. Higher-order factorial moments up to order~${m-1}$ additionally allow reconstruction of all populations within the target subspace. The spectral gap of~$\hat{C}$ also provides an upper bound on the population outside the target subspace.
    
\vfil
\section*{Acknowledgment}

The authors used OpenAI’s ChatGPT-6.2 Astra to verify validity of the obtained results and to construct the rigorous check of positive semidefiniteness reported in Sec.~S5 of SM and the convexity proof reported in Sec.~S6 of SM. All results obtained with the help of AI were checked by the authors, who take full responsibility for the final mathematical arguments, results, and conclusions.

Š.B. acknowledges the support of Danmarks Grundforskningsfond (DNRF Grant No. 139, Hy-Q Center for Hybrid Quantum Networks). J.F. and M.M. acknowledge support from IGA-PrF-2026-005. PM, JP, and MM acknowledge the financial support of the Czech Science Foundation (project 25-17472S), and European Union’s HORIZON Research and Innovation Actions under Grant Agreement no. 101080173 (CLUSTEC). JP and MM acknowledge the Quantera project CLUSSTAR (8C24003) of MEYS, Czech Republic. Project CLUSSTAR has received funding from the EuropeanUnion’s Horizon 2020 Research and Innovation Programme under Grant Agreements No. 731473 and No. 101017733 (QuantERA). PM acknowledges a grant from the Programme Johannes Amos Comenius under the Ministry of Education,Youth and Sports of the Czech Republic reg. no. CZ.02.01.01/00/22$\_$008/0004649.

The authors acknowledge using several open-source software libraries~\cite{harris2020,lam2015,virtanen2020,dalcin2021, rogowski2023,Diamond2016CVXPY,Agrawal2018CVXPY,ODonoghue2016SCS, hunter2007},  in the computation and subsequent evaluation of the presented results. Additionally, J.P. acknowledges use of the computational cluster of the Department of Optics.

\bibliographystyle{apsrev4-2}
\bibliography{references}

\clearpage
\onecolumngrid

\setcounter{section}{0}
\setcounter{figure}{0}
\setcounter{table}{0}
\renewcommand{\thesection}{S\arabic{section}}
\renewcommand{\thefigure}{S\arabic{figure}}
\renewcommand{\thetable}{S\arabic{table}}

\begin{center}
{\large\bfseries Supplemental material: }\\[1em]
{\Large Moment-constrained certification of bosonic superposition states}\\[1em]
{\normalsize
\v{S}imon Br\"{a}uer$^1$, Jan Provazn\'{i}k$^2$, Michal Matul\'{i}k$^2$, Petr Marek$^2$, Jarom\'{i}r Fiur\'{a}\v{s}ek$^2$\\
 $^1$Center for Hybrid Quantum Networks (Hy-Q), Niels Bohr Institute, University of Copenhagen, Jagtvej 55A, DK-2200 Copenhagen, Denmark\\
$^2$Optics Department, Faculty of Science, Palack\'{y} University\\
17. Listopadu 12, 77146 Olomouc, Czech Republic\\
(\today)
}
\end{center}

\vspace{1em}

\section{Two-dimensional subspaces and resolving moments}
\label{sm:general-kernel}

    Consider a positive semidefinite operator
        \begin{equation}
            \hat C=\hat G^\dagger\hat G
        \end{equation}
    with the two-dimensional kernel
        \begin{equation}
            \kerop\hat C=\Span\{\ket{\psi_+},\ket{\psi_-}\}.
        \end{equation}
    We assume that $\ket{\psi_+}$ and $\ket{\psi_-}$ form an orthonormal basis of this subspace, such that $\braket{\psi_s|\psi_t}=\delta_{st}$.
    A state restricted to this subspace can be written as
        \begin{equation}
            \rho_{\rm ker} = \sum_{s,t=\pm}\rho_{st}\ket{\psi_s}\bra{\psi_t}.
        \end{equation}
    Suppose that a Hermitian observable $\hat M$ has no matrix element between the two states,
        \begin{equation}
            \bra{\psi_+}\hat M\ket{\psi_-}=0, \qquad m_s=\bra{\psi_s}\hat M\ket{\psi_s}, \qquad m_+\neq m_-.
        \end{equation}
    Then
        \begin{equation}
            \bar m=\Tr(\rho_{\rm ker}\hat M) =p_+m_++p_-m_-, \qquad p_s=\rho_{ss},
        \end{equation}
    with $p_++p_-=1$. For $m_+<m_-$,
        \begin{equation}
            p_+=\frac{m_--\bar m}{m_--m_+}, \qquad p_-=\frac{\bar m-m_+}{m_--m_+}. \label{sm:two-populations}
        \end{equation}
    Once the state is known to lie in this subspace, a single expectation value determines the populations of $\ket{\psi_+}$ and $\ket{\psi_-}$. It does not determine their coherence $\rho_{+-}$. However, if $\bar m$ equals one of the endpoint values $m_s$, the other population is zero. Positivity then requires $|\rho_{+-}|^2\leq p_+p_-=0$, so the state must be the pure target $\ket{\psi_s}$. This explains why $\bar C=0$ and $\bar m=m_s$ uniquely identify the target state.

    When $\bar C>0$, the state may also contain components outside this two-dimensional subspace, and Eq.~\eqref{sm:two-populations} cannot be used alone. The measured values $\bar C$ and $\bar m$ must then be considered together in the moment-constrained optimization introduced in Sec. V of the main text.

\section{Coherent cat states: common nullifier and moments}
\label{sm:coherent}

    For coherent cat states, the common nullifier is
        \begin{equation}
            \hat G_{\rm coh}(\alpha)=\hat a^2-\alpha^2.
        \end{equation}
    Consider $\ket{\psi}=\sum_{n=0}^{\infty}c_n\ket{n}$ satisfying $\hat G_{\rm coh}\ket{\psi}=0$. Comparing the coefficients of $\ket{n}$ gives
        \begin{equation}
            c_{n+2} = \frac{\alpha^2}{\sqrt{(n+1)(n+2)}}c_n.
            \label{sm:coherent-recurrence}
        \end{equation}
    This relation connects only Fock coefficients of the same parity. The two independent coefficients $c_0$ and $c_1$ determine the even and odd sequences. Iteration gives
        \begin{align}
            c_{2k} &=c_0\frac{\alpha^{2k}}{\sqrt{(2k)!}}, \nonumber\\
            c_{2k+1} &=c_1\frac{\alpha^{2k}}{\sqrt{(2k+1)!}}.
        \end{align}
    Both sequences are normalizable for finite $\alpha$. For $\alpha\neq0$, their normalized forms are the even and odd coherent cat states $|\alpha_{+}\rangle$ and $|\alpha_{-}\rangle$; at $\alpha=0$, the states are understood as $\ket{\alpha_+}=\ket{0}$ and $\ket{\alpha_-}=\ket{1}$, with the latter defined by the limit $\alpha\to0$ up to a global phase. Therefore,
        \begin{equation}
            \kerop\hat C_{\rm coh}(\alpha) = \Span\{\ket{\alpha_+},\ket{\alpha_-}\}.
        \end{equation}
    
    At fixed $\alpha$, evaluating $\langle\hat C_{\rm coh}\rangle   =\langle\hat n(\hat n-1)\rangle -2\operatorname{Re}[\alpha^{*2}\langle\hat a^2\rangle] +|\alpha|^4$ requires the second factorial photon-number moment and a single real combination of the anomalous second moments.

\section{Superpositions of oppositely squeezed vacua}
\label{sm:squeezed}

    With $\lambda=\tanh r$, the two squeezed vacua obey $\hat a\ket{\pm r}=\pm\lambda\hat a^\dagger\ket{\pm r}$ and share the nullifier $\hat G_{\rm sq}=\lambda^2(\hat a^\dagger)^4-\hat n(\hat n-2)$ derived in Sec.~III of the main text. To determine its full kernel, write $\ket{\psi}=\sum_{n=0}^{\infty}c_n\ket{n}$ and impose $\hat G_{\rm sq}\ket{\psi}=0$.

    Comparing the Fock-state coefficients gives $c_1=c_3=0$, while $c_0$ and $c_2$ remain independent. The remaining coefficients satisfy
        \begin{equation}
            c_{n+4}=\lambda^2\sqrt{\frac{(n+1)(n+3)}{(n+2)(n+4)}}\,c_n.
            \label{sm:squeezed-recurrence}
        \end{equation}
    The recurrence connects Fock coefficients whose photon numbers differ by four. The coefficient $c_0$ determines the sequence with $n\equiv0\pmod 4$, while $c_2$ determines the sequence with $n\equiv2\pmod 4$. Both sequences are normalizable for finite $r$, since $|\lambda|<1$. These are precisely the photon-number sectors occupied by the symmetric and antisymmetric superpositions $\ket{r_+}$ and $\ket{r_-}$. Thus every normalizable solution is a linear combination of these two states, and
        \begin{equation}
            \kerop\hat C_{\rm sq}(r)=\Span\{\ket{r_+},\ket{r_-}\}.
        \end{equation}
    At $r=0$, the nullifier reduces to $-\hat n(\hat n-2)$, and the kernel becomes $\Span\{\ket{0},\ket{2}\}$, with the antisymmetric state understood in the limit $r\to0$ up to a global phase.

    The corresponding positive semidefinite operator is $\hat C_{\rm sq}=\hat G_{\rm sq}^\dagger\hat G_{\rm sq}$. To identify the moments needed to determine its expectation value, we express it in normal order. Defining $\hat F_k=(\hat a^\dagger)^k\hat a^k$, we obtain
        \begin{align}
            \hat C_{\rm sq}={}& (1+\lambda^4)\hat F_4        +(2+16\lambda^4)\hat F_3 +(72\lambda^4-1)\hat F_2          +(96\lambda^4+1)\hat F_1 +24\lambda^4\id \nonumber\\
            &-\lambda^2\left[\hat a^{\dagger 2}\hat a^6 +7\hat a^\dagger\hat a^5 +8\hat a^4 +\hat a^{\dagger 6}\hat a^2 +7\hat a^{\dagger 5}\hat a +8\hat a^{\dagger 4} \right].
            \label{sm:Csq-normal-ordered}
        \end{align}
    This expression contains normally ordered moments up to eighth order. Their measured values determine $\bar C_{\rm sq}$ without reconstructing the full density matrix. Together with $\bar n$, it provides the two constraints used in the squeezed-state SDP. For completeness, we also provide normally ordered form of the operator $\hat{C}_{\mathrm{sq}}^\prime$ constructed from the cubic squeezed-state nullifier,
        \[
            \hat{C}'_{\rm sq} =(1+\lambda^4)\hat{F}_3 +(9\lambda^4-1)\hat{F}_2 +(18\lambda^4+1)\hat{F}_1 +6\lambda^4\hat{\id} -\lambda^2\left[ (\hat a^\dagger)^5\hat a +\hat a^\dagger\hat a^5 +2(\hat a^\dagger)^4 +2\hat a^4 \right].
        \]

    The overlap and photon-number matrix element are
        \begin{equation}
            \kappa_r=[\cosh(2r)]^{-1/2},\qquad
            \bra{r}\hat n\ket{-r}=-\sinh^2r\,\kappa_r^3.
        \end{equation}
    Consequently, the mean photon numbers of the symmetric and antisymmetric superpositions are
        \begin{equation}
            \bar n_{r,s}=\sinh^2r\frac{1-s\kappa_r^3}{1+s\kappa_r},
        \end{equation}
    and their difference is
        \begin{equation}
            \bar n_{r,-}-\bar n_{r,+} =\frac{2\cosh^2r}{\sqrt{\cosh(2r)}}.
        \end{equation}

\section{Catability and spectral-gap fidelity bounds}
\label{sm:catability}

    For coherent cat states and superpositions of oppositely squeezed vacua, the bounds on the corresponding symmetry expectation values determine an interval for the mean value $\bar O_s$ of the parent operator $\hat O_s$, as described in the main text. For $\hat O_s=\hat C+\gamma(\id-s\hat Q)$, where $\hat Q$ denotes the corresponding symmetry observable, let $\bar Q_{\min}$ and $\bar Q_{\max}$ be its certified lower and upper bounds. The upper bound on the parent-operator expectation value is then
        \begin{equation}
            \bar O_s^{\rm UB}=
            \begin{cases}
                \bar C+\gamma(1-\bar Q_{\min}), & s=+1,\\
                \bar C+\gamma(1+\bar Q_{\max}), & s=-1.
            \end{cases}
        \end{equation}
    The Gaussian reference value entering the catability metric is
        \begin{equation}
            B_s=\inf_{\hat\rho_{\rm G}\in\mathcal G}
            \Tr(\hat\rho_{\rm G}\hat O_s),
        \end{equation}
    where $\mathcal G$ denotes the set of single-mode Gaussian states. This value is calculated separately for each target state and each choice of the penalty weight $\gamma$. Since a mixed Gaussian state can be expressed as a mixture of displaced pure Gaussian states, and the expectation value is linear in the density operator, the minimization can be restricted to pure displaced squeezed vacua. Dividing the bounds on $\bar O_s$ by $B_s>0$ gives the corresponding catability interval. If its upper endpoint satisfies $\bar O_s^{\rm UB}/B_s<1$, all states compatible with the measured values lie below the Gaussian reference.

    The condition $B_s>0$ is necessary for this normalization. In particular, when the symmetric coherent or squeezed target reduces to the vacuum at $\alpha=0$ or $r=0$, respectively, we have $B_+=0$. In these cases, the normalized catability is not defined, although bounds on the unnormalized expectation value $\bar O_+$ remain valid.

    The spectrum of the parent operator provides another way to estimate the target fidelity. Suppose that $\hat O_s$ is positive semidefinite, has the unique zero-energy state $\ket{\psi_s}$, and has the smallest nonzero spectral value
        \begin{equation}
            \Delta_s=\inf[\operatorname{spec}(\hat O_s)\setminus\{0\}]>0.
        \end{equation}
    The operator then satisfies
        \begin{equation}
            \hat O_s\geq\Delta_s(\id-\hat P_s),
        \end{equation}
    where $\hat P_s=\ket{\psi_s}\bra{\psi_s}$. Taking the expectation value gives the fidelity bound
        \begin{equation}
            F_s\geq1-\frac{\bar O_s}{\Delta_s}
            \geq1-\frac{\bar O_s^{\rm UB}}{\Delta_s}.
            \label{sm:gap-bound}
        \end{equation}
    Here, $\Delta_s$ is the spectral gap of the complete symmetry-resolved parent operator, evaluated for the same target parameters and penalty weight $\gamma$ used to determine $\bar O_s^{\rm UB}$. The same argument applies to the parent operator constructed for Fock-state superpositions. This bound is complementary to the direct fidelity SDP, which uses the measured expectation values as separate constraints and can provide a tighter estimate.

    Applying the same argument to $\hat C$ bounds the population outside its kernel by $1-\Tr(\hat\rho\hat P_C)\leq\bar C/\Delta_C$, where $\hat P_C$ projects onto $\kerop\hat C$ and $\Delta_C>0$ is the smallest nonzero spectral value of $\hat C$. The gap $\Delta_s$ controls fidelity to a particular target and depends on the penalty weight $\gamma$, whereas $\Delta_C$ controls leakage from the entire kernel and is independent of $\gamma$.

    At $\alpha=0$, the coherent-cat operator becomes $\hat C_{\rm coh}=\hat n(\hat n-1)$ with $\Delta_C=2$. At $r=0$, the squeezed-state operator becomes $\hat C_{\rm sq}=[\hat n(\hat n-2)]^2$ with $\Delta_C=1$. For the parameters used in the numerical examples, we obtain $\Delta_C\simeq2.326905$ for coherent cats with $|\alpha|=0.8$ and $\Delta_C\simeq0.941318$ for oppositely squeezed vacua with $r=0.65$.

\section{Truncation of semidefinite programs and rigorous lower bounds}
\label{sm:loss}

A lower bound on state fidelity $F=\langle \psi |\hat{\rho}|\psi\rangle$ based on knowledge of mean values of two operators $\hat{C}$ and $\hat{n}$ can be obtained by solving a semidefinite program. Its dual form involves the  maximization of
        \begin{equation}
            F_{\mathrm{min}}= y_0+y_1\bar C+y_2\bar n.
            \label{sm:full-fidelity-bound}
        \end{equation}
over three real parameters $y_j$ under the constraint 
        \begin{equation}
            \hat H= |\psi\rangle\langle\psi|-y_0\id-y_1\hat C-y_2\hat n\geq0.
            \label{sm:full-dual}
        \end{equation}
In practice, this semidefinite program  is solved by introducing a Fock-state cutoff $N$, which reduces the operators in (\ref{sm:full-dual}) to finite-dimensional matrices. The cutoff $N$ is chosen sufficiently high such that the effective subspace accommodates the state $|\psi\rangle$ and the numerically calculated bound does not change when $N$ is increased further.  The squeezed example needs a larger cutoff because its photon-number distribution is broader and $\hat C_{\rm sq}$ contains higher powers of $\hat n$.

    \begin{table}[t]
        \caption{Parameters of the pure-loss benchmark  at $\eta=0.8$.}
        \label{tab:sm-full-space}
        \begin{ruledtabular}
            \begin{tabular}{lcc}
                Quantity & Coherent target & Squeezed target \\
                \hline
                                Symmetry sector & $s=+1$ & $s=+1$ \\
                Target parameter & $|\alpha|=0.8$ & $r=0.65$ \\
                Fock-space dimension $N$ & $24$ & $50$ \\
                  Measured constraints & $\bar C_{\rm coh},\bar n$ & $\bar C_{\rm sq},\bar n$ \\
                $y_0$ & $1.35320584$ & $1.05530322$ \\
                $y_1$ & $-4.420435$ & $-0.049822$ \\
                $y_2$ & $-1.20552$ & $-0.845036$ \\
                Projector bound $\epsilon_N$ & $6\times 10^{-15}$ & $10^{-8}$ \\
                Tail bound $d$ & $2330$ & $384900$ \\
               Fidelity  lower bound $F_{\mathrm{min}}$ & $0.9321106$ &  $0.8761883$ \\
            \end{tabular}
        \end{ruledtabular}
    \end{table}

However, for any finite $N$,  the solution of the truncated problem does not establish a truly rigorous lower bound on the fidelity.
To establish such bound, we must prove  the dual operator inequality (\ref{sm:full-dual})    on the full infinite-dimensional Fock space. 
   If this inequality holds, then the fidelity $F$  of every physical state $\hat{\rho}$ with finite expectations of the relevant operators satisfies $F\geq F_{\mathrm{min}}$.
    For the certificates considered here, $y_1<0$ and $y_2<0$. We introduce $z_1=-y_1>0$ and $z_2=-y_2>0$. We also introduce  projector onto the finite-dimensional subspace spanned by Fock states up to $|N-1\rangle$, 
            \begin{equation}
            \hat P_N=\sum_{n=0}^{N-1}\ket{n}\bra{n},
        \end{equation}
     and its orthogonal counterpart  $\hat Q_N=\hat{\id}-\hat P_N$. We define state $|\phi_N\rangle$ as a normalized truncated version of the state $|\psi\rangle$,
        \begin{equation}
            \ket{\phi_N}=
            \frac{\hat P_N\ket{\psi}}{\sqrt{1-\epsilon_N^2}},
            \qquad 
                        \epsilon_N^2=\|\hat Q_N\ket{\psi}\|^2.
        \end{equation}
The exact and the truncated states satisfy
        \begin{equation}
            \left\|
            \ket{\psi}\bra{\psi}
            -\ket{\phi_N}\bra{\phi_N}
            \right\|=\epsilon_N,
        \end{equation}
where the norm is the operator norm. Consequently, $ |\psi\rangle\langle \psi|\geq |\phi_N\rangle \langle\phi_N|- \epsilon_N\id,$ which  gives the operator inequality
        \begin{equation}        
            \hat H\geq \hat{G}=
            \ket{\phi_N}\bra{\phi_N}
            +z_1\hat C+z_2\hat n-(y_0+\epsilon_N)\id.         
            \label{sm:auxiliary-dual}
        \end{equation}
    We decompose $\hat{G}$ into blocks acting on the finite subspace and its infinite-dimensional complement,
        \begin{equation}          
            \hat G=\hat{A}+\hat{B}+\hat{B^\dagger}+\hat{D},
        \end{equation}
  where $\hat{A}=\hat P_N \hat{ G}\hat P_N$, $B=\hat P_N\hat{G}\hat Q_N$, and $\hat{D}=\hat Q_N\hat{G}\hat Q_N$. A sufficient condition for positivity of the full operator $\hat{G}$ is
        \begin{equation}           
           \hat{ D}\geq d\hat{Q}_N,\qquad
           \hat{A}-\frac{\hat{B}\hat{B}^\dagger}{d}\geq0,\qquad d>0.        
            \label{sm:schur-condition}
        \end{equation}
  Indeed, these inequalities imply that the quadratic form of $\hat{G}$ is nonnegative by completing the square. Consider a normalized state $|\omega\rangle$ and define
    $|u\rangle=\hat P_N|\omega\rangle$ and $|v\rangle=\hat Q_N|\omega\rangle$. We have
    \[
    \langle \omega|\hat{G}|\omega\rangle\geq  \langle u|\hat{A}|u\rangle+\langle u|\hat{B}|v\rangle+\langle v|\hat{B^\dagger}|u\rangle + d\langle v|v\rangle=
   \langle u| \left(\hat{A}-d^{-1}\hat{B}\hat{B}^\dagger\right)|u\rangle +d^{-1}\left\| d|v\rangle+\hat{B}^\dagger|u\rangle\right\|^2.    
    \]
    The operator $\hat{A}-d^{-1}\hat{B}\hat{B}^\dagger$ has finite support, and checking its positive semidefiniteness is thus equivalent to checking the positive semidefiniteness of a finite matrix, which can be done numerically. 

The lower bound $\hat{D}\geq d\hat{Q}_N$ means that $\hat{D}$ is larger than $d\hat{\id}$ on its support. This property of the infinite-dimensional block $\hat{D}$ can be verified  analytically using the diagonal dominance which provides a sufficient condition for the lower bound to hold,
    \begin{equation}
   q(n)=D_{nn}-\sum_{k\neq n, k\geq N}|D_{nk}| \geq d, \qquad n \geq N.
    \end{equation}
    Here $D_{nk}$ denotes matrix elements of the operator $\hat{D}$ in Fock basis. For the superpositions of coherent states and superpositions of squeezed vacuum states the operator $\hat{D}$ has only a finite number of nonzero off-diagonal elements for each $n$. For the superpositions of coherent states, we make use the inequality 
    \begin{equation}
    \sqrt{n(n-1)}+\sqrt{(n+1)(n+2)}\leq 2n+1
    \end{equation}
  to   explicitly obtain
        \begin{equation}
            q_{\rm coh}(n) \geq \tilde{q}_{\mathrm{coh}}(n)=
            z_1\left[n(n-1)+|\alpha|^4-|\alpha|^2(2n+1)\right]+z_2n-y_0-\epsilon_N.
            \label{sm:coh-tail}
        \end{equation}
  For the squeezed-state superpositions, putting $t=\tanh^2r$ we analogously derive the following lower bound,
        \begin{equation}
            q_{\rm sq}(n) \geq  \tilde{q}_{\mathrm{sq}}=
            z_1\left[
                n^2(n-2)^2+t^2(n+1)^4
                -t\left((n+4)^4+n^4\right)  \right]+z_2n-y_0-\epsilon_N.
            \label{sm:sq-tail}
        \end{equation}
Consequently, $q(n)\geq d$ for every $n\geq N$ implies $D\geq d\id$.

  For the coherent target and parameters listed in Table S1, the quadratic polynomial $\tilde{q}_{\mathrm{coh}}(n)$ achieves its minimum at $n\approx 1.00364$ and for $n>2$ it is an increasing function of $n$. Therefore, $d=\tilde{q}_{\mathrm{coh}}(N)$, rounded down, where $N=24$. Similarly, the polynomial $q_{sq}(n)$ achieves its minimum at $n\approx 16.48937$. Therefore, we can conservatively choose 
  $d=\tilde{q}_{sq}(N)$ with $N=70$.  The value listed in table S1 if further rounded down. The positive semidefiniteness of  $A-BB^\dagger/d$ was checked for both the considered examples with Mathematica. To pass the positive-semidefiniteness check, the values of $y_0$ had to be reduced with respect to the candidate values obtained by solving the truncated SDP by about $10^{-6}$, resulting in the corresponding negligible reduction of the fidelity lower bound.
The parameters used for the two certificates are summarized in Table~\ref{tab:sm-full-space}. The displayed decimal coefficients $y_j$ are treated as exact values in the verification.
The Fock cutoffs $N$ are chosen such that the projector errors $\epsilon_N$ are extremely small and their impact is negligible. Nevertheless, they are retained in the calculation for completeness.

\section{Multicomponent coherent cats: construction and moment resolution}
\label{sm:multicomponent}

    \subsection{Fock-basis expansion and normalization}
    
        We now consider $m\geq2$ coherent states equally spaced on a circle in phase space, with amplitudes $\alpha e^{2\pi i k/m}$ for $k=0,\ldots,m-1$. We assume $\alpha\neq0$, while the zero-amplitude limit is discussed below. Their normalized superpositions are
            \begin{equation}
                \ket{\alpha_j^{(m)}}=\frac{1}{\sqrt{\mathcal N_j^{(m)}}}\sum_{k=0}^{m-1}e^{-2\pi i kj/m}\ket{\alpha e^{2\pi i k/m}},\qquad j=0,\ldots,m-1,
                \label{eq:general-m-headed}
            \end{equation}
        where $\mathcal N_j^{(m)}$ is the normalization factor. These states generalize the even and odd coherent cats and occupy distinct photon-number residue classes modulo $m$.
    
        Using the Fock expansion $\ket{\beta}=e^{-|\beta|^2/2}\sum_{n=0}^{\infty}\beta^n\ket n/\sqrt{n!}$, the sum over coherent components becomes
            \begin{equation}
                \ket{\alpha_j^{(m)}}\propto\sum_{n=0}^{\infty}\frac{\alpha^n}{\sqrt{n!}}\left(\sum_{k=0}^{m-1}e^{2\pi i k(n-j)/m}\right)\ket n.
            \end{equation}
        The root-of-unity identity
            \begin{equation}
                \sum_{k=0}^{m-1}e^{2\pi i k(n-j)/m}=
                \begin{cases}
                    m,&n\equiv j\pmod m,\\
                    0,&\text{otherwise},
                \end{cases}
            \end{equation}
        shows that only photon numbers $n=m\ell+j$ contribute, with $\ell=0,1,\ldots$.
    
        We define the filtered exponential sums as functions of a nonnegative argument $z$,
            \begin{equation}
                S_j^{(m)}(z)=\sum_{\ell=0}^{\infty}\frac{z^{m\ell+j}}{(m\ell+j)!},\qquad j=0,\ldots,m-1.
                \label{Sseries}
            \end{equation}
        Their normalization factors are $\mathcal N_j^{(m)}=m^2e^{-|\alpha|^2}S_j^{(m)}(|\alpha|^2)$. Hence the normalized Fock expansions are
            \begin{equation}
                \ket{\alpha_j^{(m)}}=\frac{1}{\sqrt{S_j^{(m)}(|\alpha|^2)}}\sum_{\ell=0}^{\infty}\frac{\alpha^{m\ell+j}}{\sqrt{(m\ell+j)!}}\ket{m\ell+j}.
                \label{eq:normalized-branch}
            \end{equation}
        Equivalently, the filtered sums have the finite representation
            \begin{equation}
                S_j^{(m)}(z)=\frac1m\sum_{q=0}^{m-1}\omega^{-jq}e^{z\omega^q},\qquad\omega=e^{2\pi i/m}.
                \label{Sjmdefinition}
            \end{equation}

    \subsection{Common nullifier and factorial moments}
    
        Each component obeys $\hat a^m\ket{\alpha e^{2\pi i k/m}}=\alpha^m\ket{\alpha e^{2\pi i k/m}}$. Thus the common nullifier is $\hat G_m=\hat a^m-\alpha^m$, and its positive semidefinite operator reads
            \begin{equation}
                \hat C_m(\alpha)=(\hat a^{\dagger m}-\alpha^{*m})(\hat a^m-\alpha^m).
                \label{eq:Cm}
            \end{equation}
        The kernel is exactly $m$-dimensional. Indeed, for $\ket\psi=\sum_{n=0}^{\infty}c_n\ket n$, the nullifier equation yields
            \begin{equation}
                c_{n+m}=\frac{\alpha^m}{\sqrt{(n+1)(n+2)\cdots(n+m)}}c_n.
            \end{equation}
        The independent initial coefficients $c_0,\ldots,c_{m-1}$ generate $m$ normalizable sequences, corresponding to the orthonormal states $\ket{\alpha_j^{(m)}}$ for $\alpha\neq0$. At $\alpha=0$, the kernel becomes $\Span\{\ket{0},\ldots,\ket{m-1}\}$, and the normalized superposition states approach the corresponding Fock states $\ket j$, up to global phases.
    
        We use the factorial photon-number operators and their expectation values,
            \begin{equation}
                \hat M_\ell=(\hat a^\dagger)^\ell\hat a^\ell,\qquad M_\ell=\langle\hat M_\ell\rangle,\qquad\ell=1,2,\ldots.
                \label{eq:factorial-def}
            \end{equation}
        In particular, $M_1=\langle\hat n\rangle$, $M_2=\langle\hat n(\hat n-1)\rangle$, and $M_3=\langle\hat n(\hat n-1)(\hat n-2)\rangle$. Substituting the normalized Fock expansion, we obtain for each state
            \begin{equation}
                M_{\ell,j}^{(m)}=\bra{\alpha_j^{(m)}}\hat M_\ell\ket{\alpha_j^{(m)}}=|\alpha|^{2\ell}\frac{S_{j-\ell}^{(m)}(|\alpha|^2)}{S_j^{(m)}(|\alpha|^2)},
                \label{eq:general-factorial}
            \end{equation}
        where all indices on $S_j^{(m)}$ are understood modulo $m$. In particular,
            \begin{equation}
                \bar n_j^{(m)}=|\alpha|^2\frac{S_{j-1}^{(m)}(|\alpha|^2)}{S_j^{(m)}(|\alpha|^2)}.
                \label{eq:nbar-general}
            \end{equation}

    \subsection{Factorial moments and convexity}
        Here we prove that the knowledge of the first two factorial moments allows to resolve and certify any of the $m$ superposition states $|\alpha_j^{(m)}\rangle$ within the $m$-dimensional subspace that they span.  We fix $m$ and consider the first two factorial moments of the superposition states  $|\alpha_j^{(m)}\rangle$, which are specific cases of the general Eq. (\ref{eq:general-factorial}),
            \begin{equation}
                \mu_j=\langle \hat{n}\rangle_j=z\frac{S_{j-1}^{(m)}(z)}{S_j^{(m)}(z)},
                \qquad \nu_j=\langle \hat{n}(\hat{n}-1)\rangle_j=z^2\frac{S_{j-2}^{(m)}(z)}{S_j^{(m)}(z)}.
            \end{equation}
    where $z=|\alpha|^2$. We associate a point in a plane $q_j=(\nu_j,\mu_j)$ with each superposition state. 
    
    We now prove that these $m$ points represent vertices of a convex polygon in a plane. This geometry is illustrated for $m=3,5,7$ and $\alpha=1,2$ in Fig.~3 of the main text. Specifically, we show that, for $m\ge3$ and every $z=|\alpha|^2>0$, any three points $(q_i,q_j,q_k)$ taken in cyclic order $i<j<k$ have the same orientation. Here and in what follows the subscripts should be taken modulo $m$, for example $q_{m}=q_0$. The signed area of the triangle formed by the points $q_i$, $q_j$, and $q_k$ reads
        \begin{equation}
            A_{ijk}=\frac{1}{2}\left[(\nu_j-\nu_i)(\mu_k-\mu_i) -(\mu_j-\mu_i)(\nu_k-\nu_i)\right].
        \end{equation}
    $A_{ijk}$ is positive for a counterclockwise turn, negative for a clockwise turn, and zero for three collinear points. After some algebra we find that 
        \begin{equation}
            A_{ijk}=-\frac{z^3 D_{ijk}(z)}{2S_i^{(m)}(z) S_j^{(m)}(z) S_k^{(m)}(z)}
        \end{equation}
    where
        \begin{equation}
             D_{ijk}(z)=\det\!\left(\begin{array}{c}r_i(z)\\r_j(z)\\r_k(z)\end{array}\right), \qquad             r_i(z)=\left[S_i^{(m)}(z),S_{i-1}^{(m)}(z),S_{i-2}^{(m)}(z)\right].
               \label{Ddefinition}
        \end{equation}
    All $S_i^{(m)}(z)$ are positive for $z>0$, so it suffices to show $D_{ijk}(z)>0$ for $i<j<k$ (modulo $m$).

    The series (\ref{Sseries}) defining $S_i$ gives 
        \begin{equation}
            \frac{d S_{i}^{(m)}(z)}{dz}=S_{i-1}^{(m)}(z),
        \end{equation}
    with indices taken modulo $m$ and prime denotes the derivative with respect to $z$. Hence $r_i'=r_{i-1}$. Applying the product rule to the three rows of the determinant in Eq. (\ref{Ddefinition}) gives
        \begin{equation}
             D'_{ijk}=D_{i-1,j,k}+D_{i,j-1,k}+D_{i,j,k-1},
             \label{Dderivative}
        \end{equation}
where the arguments of the functions $D_{ijk}$ are dropped for brevity.
At $z=0$ only $S_0$ is nonzero, and $S_0=1$. Thus $r_0,r_1,r_2$
are the three unit rows and all remaining rows vanish. Among the
ordered triples, initially $D_{012}=1$ and all other $D_{ijk}=0$.
Note that $D_{ijk}=0$ whenever two of the indices are equal, so those terms vanish. Furthermore, $D_{ijk}=D_{jki}$ thanks to the properties of the determinant, because the change of indices is an even permutation. For $i=0$ we thus have  $D_{-1,j,k}=D_{m-1,j,k}=D_{j,k,m-1}$. Consequently, each $D'_{ijk}$ is a linear combination of ordered triplets $D_{abc}$ with non-negative coefficients. As an example, take 
 $m=5$, with sites $0,1,2,3,4$. For the ordered triple $(0,2,3)$, the derivative is
\begin{equation}
D'_{0,2,3}=D_{-1,2,3}+D_{0,1,3}+D_{0,2,2}=D_{0,1,3}+D_{2,3,4}.
\end{equation}

We collect the \(D_{ijk}(z)\), \(0\le i<j<k<m\), into a vector \(\mathbf D(z)\). The expression (\ref{Dderivative})  gives a system of linear differential equations with constant coefficients,
\begin{equation}
\mathbf D'(z)=A\mathbf D(z),
\end{equation}
where $A$ is entrywise nonnegative. Since $\mathbf D(0)$ has a single nonzero entry, $D_{012}(0)=1$, the solution is
\begin{equation}
\mathbf D(z)=e^{zA}\mathbf D(0)=\sum_{n=0}^{\infty}\frac{z^n}{n!}A^n\mathbf D(0).
\end{equation}
Every term is entrywise nonnegative for $z\ge 0$.

To prove strict positivity for any ordered triple, consider $D^{(p)}_{ijk}(z)$ calculated by repeated recursive application of the expression (\ref{Dderivative}), where  $p=i+j+k-3$. The resulting expression will contain a term corresponding to lowering $i$ to $0$, $j$ to $1$, and $k$ to $2$. This gives a term $D_{012}(0)=1$. Thus the \((i,j,k)\) component of \(A^p\mathbf D(0)\) is at least one, and
\begin{equation}
D_{ijk}(z)\ge \frac{z^p}{p!}>0\qquad (z>0).
\end{equation}

Every triangle of points $q_j$ in cyclic order consequently turns clockwise.  To select a particular
vertex $q_j$, we can draw a line  joining its two neighbors $q_{j-1}$ and  $q_{j+1}$ and translate it 
parallel to itself toward $q_j$. This construction yields the following operator whose expectation value certifies the superposition state $|\alpha_j^{(m)}\rangle$
\begin{equation}
\hat{M}=(\mu_{j+1}-\mu_{j-1}) \hat{n}(\hat{n}-1)-(\nu_{j+1}-\nu_{j-1}) \hat{n}.
\end{equation}

    \subsection{Population reconstruction and moment geometry}
    \label{sm:geometry}
    
        A state supported on $\kerop\hat C_m$ can have both populations and coherences between the superposition states. Since $\hat M_\ell$ is diagonal in the Fock basis and the states $\ket{\alpha_j^{(m)}}$ occupy disjoint photon-number residue classes, its matrix elements between different superposition states vanish. Consequently, only the populations $p_j=\bra{\alpha_j^{(m)}}\rho\ket{\alpha_j^{(m)}}$ enter its expectation value:
            \begin{equation}
                M_\ell=\sum_{j=0}^{m-1}p_jM_{\ell,j}^{(m)},\qquad\sum_{j=0}^{m-1}p_j=1.
                \label{eq:moment-mixture}
            \end{equation}
        Thus, photon-number moments do not determine coherences between distinct residue classes. The $m$ populations contain $m-1$ independent parameters, so complete reconstruction requires at least $m-1$ independent diagonal moments. Distinguishing only the $m$ ideal states can require fewer.
    
        For the first $m-1$ factorial moments, together with $M_0=1$, the population reconstruction equations take the form
            \begin{equation}
                \begin{pmatrix}1\\M_1\\\vdots\\M_{m-1}\end{pmatrix}
                =\mathsf A^{(m)}
                \begin{pmatrix}p_0\\p_1\\\vdots\\p_{m-1}\end{pmatrix},
                \qquad
                \mathsf A_{\ell j}^{(m)}
                =|\alpha|^{2\ell}
                \frac{S_{j-\ell}^{(m)}(|\alpha|^2)}{S_j^{(m)}(|\alpha|^2)},
                \quad\ell,j=0,\ldots,m-1.
            \end{equation}
        The matrix with entries $S_{j-\ell}^{(m)}(|\alpha|^2)$ is circulant and has eigenvalues $\exp(|\alpha|^2\omega^q)$ for $q=0,\ldots,m-1$. Their product equals unity because $\sum_q\omega^q=0$. The remaining factors in $\mathsf A^{(m)}$ depend only on the row or column indices. Their contributions to the determinant are $\prod_{\ell=0}^{m-1}|\alpha|^{2\ell}=|\alpha|^{m(m-1)}$ and $\prod_{j=0}^{m-1}[S_j^{(m)}(|\alpha|^2)]^{-1}$, respectively. Hence
            \begin{equation}
                \det\mathsf A^{(m)}=\frac{|\alpha|^{m(m-1)}}{\prod_{j=0}^{m-1}S_j^{(m)}(|\alpha|^2)}>0,\qquad|\alpha|>0.
                \label{sm:general-moment-determinant}
            \end{equation}
        Therefore, for every nonzero coherent amplitude, the first $m-1$ factorial moments together with normalization uniquely determine all populations within the kernel. The inverse may nevertheless become poorly conditioned for particular amplitudes, making measurement uncertainties important. In particular, the moment vectors become increasingly difficult to distinguish at large amplitudes, although the reconstruction matrix remains invertible for every finite nonzero $\alpha$.
    
        Geometrically, the moment vector $\bm v_j=(M_{1,j}^{(m)},\ldots,M_{m-1,j}^{(m)})$ represents a vertex, while an arbitrary supported state gives the convex combination $\bm M=\sum_jp_j\bm v_j$. Since the matrix above is invertible, these vertices define an $(m-1)$-dimensional simplex. This is a line segment for $m=2$, a triangle for $m=3$, and a tetrahedron for $m=4$. For example, the four vertices of the tetrahedron are
            \begin{equation}
                \bm v_j^{(4)}=\left(
                |\alpha|^2\frac{S_{j-1}^{(4)}(|\alpha|^2)}{S_j^{(4)}(|\alpha|^2)},
                \ |\alpha|^4\frac{S_{j-2}^{(4)}(|\alpha|^2)}{S_j^{(4)}(|\alpha|^2)},
                \ |\alpha|^6\frac{S_{j-3}^{(4)}(|\alpha|^2)}{S_j^{(4)}(|\alpha|^2)}
                \right),\quad j=0,1,2,3.
            \end{equation}
        If a supported state's moment vector equals a simplex vertex, positivity forces that state to be the corresponding pure superposition. For imperfect states with nonzero $\bar C_m$, further measured moments may be incorporated as additional SDP constraints.

\section{Higher-order moment hierarchy}

    The mean photon number can distinguish even and odd coherent cat states, as discussed in the main text. However, the difference between their mean photon numbers decreases exponentially with increasing coherent amplitude. Higher-order photon-number moments may provide additional information at intermediate amplitudes, but they are subject to a similar limitation: for any fixed moment order, the difference between the even and odd states eventually vanishes exponentially. In this section, we examine these higher-order moments and discuss their usefulness and limitations for moment-constrained certification.

    We consider the normalized coherent cat states $\ket{\alpha_s}$, with $s=+1$ for the even state and $s=-1$ for the odd state. Their photon-number distributions are
        \begin{equation}
            P_s(n)=\frac{e^{-|\alpha|^2}|\alpha|^{2n}}{n!}\frac{1+s(-1)^n}{1+se^{-2|\alpha|^2}},
            \qquad n=0,1,\ldots.
        \end{equation}
    The expression for the odd state at $\alpha=0$ is understood as the limit $|\alpha|\rightarrow0$. The factorial moments $M_{k,s}=\langle(\hat a^\dagger)^k\hat a^k\rangle_s$ can then be evaluated analytically,
        \begin{equation}
            M_{k,s}=|\alpha|^{2k}\frac{1+s(-1)^ke^{-2|\alpha|^2}}{1+se^{-2|\alpha|^2}}.
        \end{equation}
    For even $k$, both states have $M_{k,s}=|\alpha|^{2k}$. For odd $k$, the moments are different, with $M_{k,+}=|\alpha|^{2k}\tanh(|\alpha|^2)$ and $M_{k,-}=|\alpha|^{2k}\coth(|\alpha|^2)$. Their difference is
        \begin{equation}
            M_{k,-}-M_{k,+}=\frac{2|\alpha|^{2k}}{\sinh(2|\alpha|^2)},\qquad k\ \mathrm{odd}.
        \end{equation}
    Higher odd factorial moments may exhibit a larger absolute separation between the even and odd coherent cat states at intermediate amplitudes. However, the separation relative to the natural scale $|\alpha|^{2k}$ satisfies
        \begin{equation}
            \frac{M_{k,-}-M_{k,+}}{|\alpha|^{2k}}
            =\frac{2}{\sinh(2|\alpha|^2)}
            \simeq4e^{-2|\alpha|^2},
            \qquad |\alpha|^2\gg1,\quad k\ \mathrm{odd}.
        \end{equation}
    Thus, the relative separation decreases exponentially with the coherent amplitude, independently of the order of the odd factorial moment. Higher moments can provide additional information for certification, but they do not eliminate this limitation. Their practical usefulness also depends on the statistical uncertainty of their measurement.

    We define the raw photon-number moments $R_k=\langle\hat n^k\rangle$ and central moments $\mu_k=\langle(\hat n-R_1)^k\rangle$. Writing $f_+=\tanh(|\alpha|^2)$ and $f_-=\coth(|\alpha|^2)$, the first four raw moments are
        \begin{align}
            R_{1,s}&=|\alpha|^2f_s, & R_{2,s}&=|\alpha|^4+|\alpha|^2f_s,\\
            R_{3,s}&=|\alpha|^6f_s+3|\alpha|^4+|\alpha|^2f_s, &
            R_{4,s}&=|\alpha|^8+6|\alpha|^6f_s+7|\alpha|^4+|\alpha|^2f_s.
        \end{align}
    The second, third, and fourth central moments follow from
        \begin{align}
            \mu_2&=R_2-R_1^2,\\
            \mu_3&=R_3-3R_1R_2+2R_1^3,\\
            \mu_4&=R_4-4R_1R_3+6R_1^2R_2-3R_1^4.
        \end{align}
    These expressions allow the central moments to be calculated without truncating the Fock space.

    \begin{figure}[t]
        \centering
        \includegraphics[width=\columnwidth]{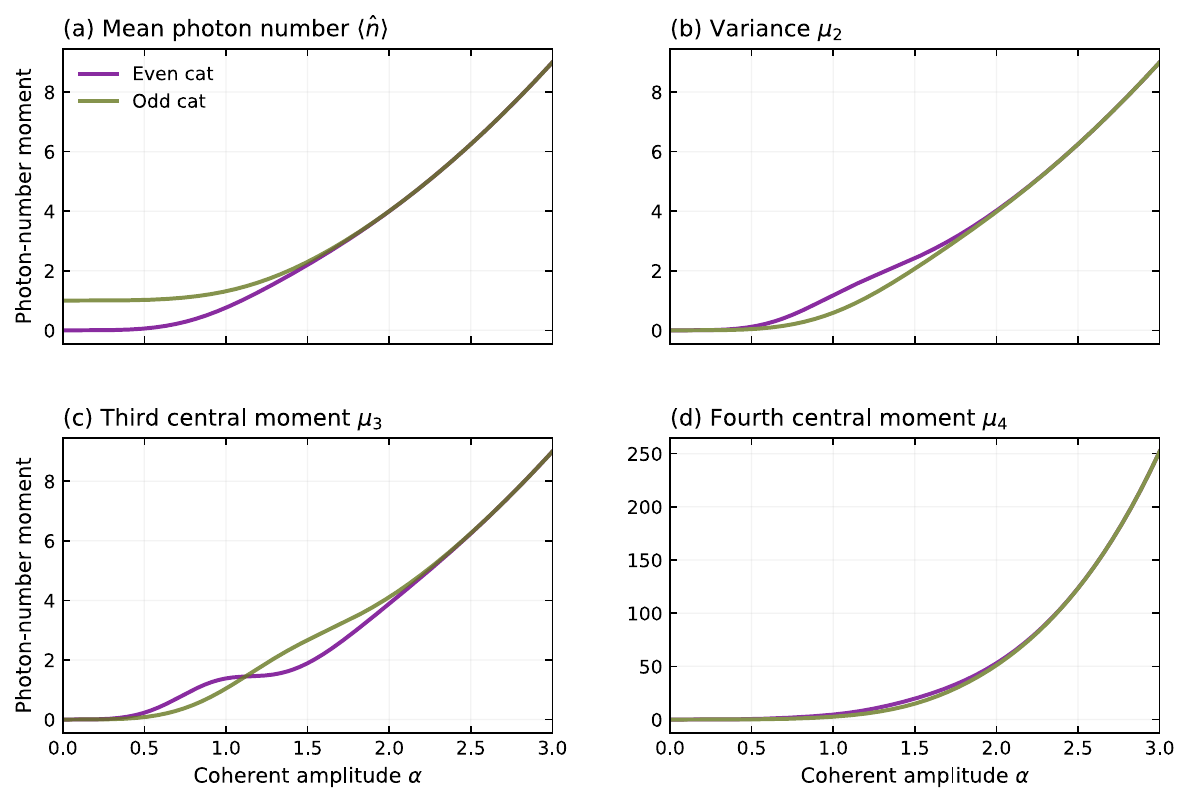}
        \caption{Photon-number moments of even and odd coherent cat states as functions of the real coherent amplitude $\alpha$. (a) Mean photon number, (b) variance, (c) third central moment, and (d) fourth central moment. The curves are calculated from the analytical expressions and independently checked using the Fock-basis photon-number distributions.}
        \label{fig:cat-higher-moments}
    \end{figure}

    Figure~\ref{fig:cat-higher-moments} illustrates how higher central moments can exhibit a more pronounced difference between the ideal even and odd coherent cat states over an intermediate range of amplitudes. The difference is particularly visible for the fourth central moment. Nevertheless, for large $|\alpha|^2$, the fixed-order photon-number moments approach those of a Poisson distribution with mean $|\alpha|^2$, with $\mu_2\rightarrow|\alpha|^2$, $\mu_3\rightarrow|\alpha|^2$, and $\mu_4\rightarrow|\alpha|^2+3|\alpha|^4$. This convergence of moments does not imply convergence of the photon-number distributions, which remain restricted to even or odd photon numbers for all amplitudes. A larger difference between ideal moments does not necessarily imply stronger experimental certification, since higher-order moments can have larger statistical uncertainties.

    The additional moments can be included in the semidefinite program introduced in Sec.~V of the main text. Let $\bar R_k$ denote the measured raw moment of order $k$. The fidelity lower bound using moments up to order $K$ is
        \begin{align}
            F_s^{\rm LB}(K)=\min_{\sigma}\quad&
            \Tr(\sigma\ket{\alpha_s}\bra{\alpha_s})\nonumber\\
            \mathrm{subject\ to}\quad&
            \sigma\geq0,\qquad\Tr\sigma=1,\nonumber\\
            &\Tr(\sigma\hat C_{\rm coh})=\bar C_{\rm coh},\nonumber\\
            &\Tr(\sigma\hat n^k)=\bar R_k,\qquad k=1,\ldots,K.
        \end{align}
    When the measured quantities are the mean $\bar n$, variance $V$, third central moment $S$, and fourth central moment $K_4$, the corresponding raw moments are
        \begin{align}
            \bar R_1&=\bar n,\\
            \bar R_2&=\bar n^2+V,\\
            \bar R_3&=\bar n^3+3\bar n V+S,\\
            \bar R_4&=\bar n^4+6\bar n^2V+4\bar n S+K_4.
        \end{align}
    The raw moments are used because they provide linear constraints on the density operator. For exact and mutually compatible measurements, adding further constraints cannot increase the set of compatible states. Consequently,
        \begin{equation}
            F_s^{\rm LB}(1)\leq F_s^{\rm LB}(2)\leq F_s^{\rm LB}(3)\leq F_s^{\rm LB}(4).
        \end{equation}
    The additional constraints can therefore improve the certified fidelity lower bound. The size of this improvement depends on the measured state and must be determined by solving the corresponding SDP. For experimentally estimated moments, confidence intervals must be included to account for statistical uncertainties.

    Finally, photon-number moments cannot distinguish all possible relative phases in a superposition of coherent states. Consider $\ket{C(\theta)}\propto\ket{\alpha}+e^{i\theta}\ket{-\alpha}$. Its photon-number distribution is
        \begin{equation}
            P_\theta(n)=\frac{e^{-|\alpha|^2}|\alpha|^{2n}}{n!}
            \frac{1+(-1)^n\cos\theta}{1+e^{-2|\alpha|^2}\cos\theta}.
        \end{equation}
    The states with $\theta=\pi/2$ and $\theta=-\pi/2$ therefore have identical photon-number distributions. No moment of $\hat n$ can distinguish them, and additional information about their coherence is necessary. For a real coherent amplitude $\alpha$, one possible observable is the imaginary part of $\langle\hat a\rangle$, since
        \begin{equation}
            \langle\hat a\rangle_\theta
            =-i\alpha\frac{e^{-2|\alpha|^2}\sin\theta}{1+e^{-2|\alpha|^2}\cos\theta}.
        \end{equation}
    The phase sensitivity of this first-order moment also decreases exponentially for large coherent amplitudes, which can make the distinction between different relative phases experimentally demanding.
    This illustrates the same limitation discussed for Fock-state superpositions in the main text: photon-number moments can distinguish states with different photon-number distributions, but coherence-sensitive measurements are required to distinguish relative phases that leave those distributions unchanged.

\end{document}